\documentclass[11pt]{article}
\usepackage[letterpaper,margin=1.0in]{geometry}
\usepackage{graphicx}
\usepackage{amsmath, amsthm, amssymb}
\usepackage{setspace}
\usepackage[table]{xcolor}
\usepackage{tcolorbox}
\usepackage{tabularx, booktabs}
\usepackage{tikz}
\usetikzlibrary{positioning, arrows.meta, shapes.geometric, calc}
\usepackage[boxruled,vlined,linesnumbered]{algorithm2e}
\usepackage{hyperref}
\usepackage{cleveref}   

\newtheorem{theorem}{Theorem}[section]
\newtheorem{definition}[theorem]{Definition}

\newtheorem{question}[theorem]{Question}
\newtheorem{lemma}[theorem]{Lemma}
\newtheorem{corollary}[theorem]{Corollary}
\newtheorem{observation}[theorem]{Observation}

\newtheorem{claim}[theorem]{Claim}

\newcommand{\NMC}{{\textsc{NMC}}}
\newcommand{\FMC}{{\textsc{FMC}}}
\newcommand{\Xbar}{\overline{X}}

\newcommand{\A}{{\cal{A}}}

\newcommand{\I}{{\cal{I}}}

\newcommand{\TildeO}{{\widetilde{O}}}
\renewcommand{\le}{\leqslant}
\renewcommand{\leq}{\leqslant}
\renewcommand{\ge}{\geqslant}
\renewcommand{\geq}{\geqslant}

\hypersetup{colorlinks,breaklinks,urlcolor=[rgb]{0,0,0},linkcolor=[rgb]{0,0,0.8},citecolor=[rgb]{0,0,0.8}}

\title{Sensitivity Oracles for Isolating Min-Cuts and\\ Steiner Min-Cuts beyond Two Edge Updates}

\author{
  Keerti Choudhary\thanks{Department of Computer Science and Engineering, IIT Delhi, India. Email: keerti@cse.iitd.ac.in} \and
  Lakshay Saggi\thanks{Department of Computer Science and Engineering, IIT Delhi, India. Email: csz228231@cse.iitd.ac.in}
}
\date{}

\begin{document}
\maketitle

\begin{abstract}
    In this work, we study sensitivity oracles for isolating and Steiner minimum cuts under edge updates. Given an unweighted undirected graph $G = (V, E)$ and a set of vertices $T \subseteq V$, an isolating cut of $T$ is a cut which keeps exactly one vertex of $T$ on one side of the cut and rest of the vertices of $T$ on the other side. On the other hand, an $S$-Steiner cut separates at least one pair of vertices of $S$.

    Isolating minimum cuts have extensive applications since their introduction by Li and Panigrahi (FOCS 2020). Motivated by this, we study the isolating min-cuts in the sensitivity oracle setting. Our primary contribution is the development of isolating min-cuts sensitivity oracles over multiple parameter regimes, while supporting an arbitrary number $f$ of edge updates. The results can be stated as follows:

    \medskip
    \noindent
    {\bf 1. Isolating min-cut sensitivity (both insertions and deletions allowed)}: We construct an oracle of size $poly(f) \cdot \widetilde{O}(n + |T|(n-|T|)^2)$ such that, given any query set $U$ of at most $f$ edge updates, the oracle identifies and reports the updated isolating minimum-cut values of all the affected terminals in $\widetilde{O}(poly(f))$ time.

    \medskip
    \noindent
    {\bf 2. Isolating min-cut sensitivity (Deletions only)}: If the queries are restricted to only edge deletions, then the above oracle can be modified to obtain an oracle of size $2^{O(f)} \cdot \widetilde{O}(n + (n-|T|)^2)$, while maintaining $\widetilde{O}(poly(f))$ query time.

    \medskip
    \noindent
    {\bf 3. Bounded Isolating min-cut sensitivity (Deletions only)}: 
    Furthermore, if we wish to report the isolating min-cut values only up to a parameter $c>0$, then we obtain a deletion-only sensitivity oracle with $2^{poly(f, c)} \cdot \widetilde{O}(n)$ space and $2^{poly(f, c)} \cdot \widetilde{O}(1)$ query time.

    \medskip

    As an application, we show how to leverage these oracles to construct the first polynomial-sized sensitivity oracles for efficiently reporting the $S$-Steiner min-cut value after arbitrary $f$ edge updates; thereby making progress on the open problem of Bhanja (ICALP 2025) of designing Steiner min-cut oracles handling more than two edge updates. Our results can be summarized as follows:

    \medskip
    \noindent
    If both insertions and deletions are allowed, we obtain an oracle with $poly(f) \cdot \widetilde{O}(|S|n^2)$ space and $\widetilde{O}(poly(f))$ query time. 
    For deletion-only queries, the oracle space can be modified to occupy  $2^{O(f) } \cdot \widetilde{O}(n^2)$ space while maintaining $\widetilde{O}(poly(f))$ query time. 
    The bounds can be further improved for $c$-bounded Steiner minimum cuts, where we obtain the following: (i) An oracle supporting both insertions and deletions with $poly(f, c) \cdot \widetilde{O}(n^2)$ space and $\widetilde{O}(poly(f, c))$ query time; (ii) a deletion-only oracle with $2^{poly(f, c)} \cdot \widetilde{O}(n)$ space and $2^{poly(f, c)} \cdot \widetilde{O}(1)$ query time.

    \medskip 
    We further establish new space lower bounds for isolating and Steiner min-cut oracles under dual edge failures, thereby establishing optimality of our deletion-only isolating min-cut oracle. 
\end{abstract}

\newpage

\section{Introduction}
Given a graph $G=(V, E)$, a sensitivity (or fault-tolerant) oracle preprocesses $G$ to create a data structure which can answer queries about certain properties about $G$ after a small batch of updates. Over the past two decades, the problem of designing efficient and compact sensitivity oracles has seen significant progress for shortest paths and distances~\cite{DTCR08, DuanP09, WeimannY13, BrandS19, ChechikC20, GrandoniVW19, GuR21, DuanR22, KarczmarzS23}, reachability~\cite{BaswanaCR16, Choudhary16, BrandS19}, and connectivity~\cite{PatrascuT:07,DuanP09, BaswanaCR16, LongS22}. 
Furthermore, recent times have seen advances in sensitivity oracles for cuts and flows~\cite{BaswanaP22, BaswanaBP22, BansalCDW24, BaswanaB24, Bhanja24, Bhanja25, AhiCPPS26, ChoudharyKS26}. The appeal of sensitivity oracles is the following: they model real-world networks which undergo failures / unwanted insertions over time, with simultaneous repair processes. Because of this, the number of updates to the underlying graph at any given point is bounded by a small value $f$ (much smaller than the large network size). So, an interesting goal is to construct sensitivity oracles with smaller space and query complexity dependence on network size, at the expense of a possible larger asymptotic dependence on the parameter $f$ (which is assumed to be small compared to the network size). Using the idea of batching, sensitivity oracles have sometimes also found uses in dynamic algorithms~\cite{BrandS19,KarczmarzS23,HuKP24}.\footnote{Note that a sensitivity oracle with fast query time does not always lead to efficient dynamic algorithms because the preprocessing time or the dependence on $f$ can be large in the sensitivity oracle.} 
Throughout this work, we will be interested mainly in the space and query time of the sensitivity oracles.

On a parallel front, the isolating min-cuts framework of Li and Panigrahi~\cite{LiP20}\footnote{An alternate equivalent formulation discovered independently by Abboud, Krauthgamer and Trabelsi~\cite{AbboudKT21}} (an isolating cut for a set of terminals $T \subseteq V$ is a cut which separates exactly one terminal from others) has found extensive algorithmic applications, like Steiner Min-Cut~\cite{LiP20}, Gomory-Hu Tree~\cite{AbboudKT21, LiPS22, Zhang22, AbboudLPS23}, constructions of cactus, Steiner-cactus representations~\cite{HeHS24}, connectivity-augmentation algorithms~\cite{CenHLP23} and several others~\cite{ChekuriQ21, MukhopadhyayN21, LiNPSY25, MordochK26}. In a nutshell, \cite{LiP20} showed that the isolating min-cut for a given set of terminals $T \subseteq V$ can be computed in {\em polylog} number of $(s,t)$-max-flow calls.

To the best of our knowledge, despite its tremendous success in static setting, the isolating min-cuts framework has not been previously studied in sensitivity / dynamic paradigm. This leads to a natural question: Does the static isolating cut framework admit a sensitivity / fault-tolerant analogue? Formally, consider the following problem:

\begin{question}
    Given an unweighted undirected graph $G$, a vertex set $T$, and a parameter $f$, construct a sensitivity oracle which, on a queried set $U$ of at most $f$ edges, returns the value of minimum isolating cut for $T$ in $G+U$.
\end{question}

Since the isolating min-cuts seems to inherently be tied to $(s,t)$-min-cuts, a worthwhile approach to answer the above question is to see if one can construct a compact and efficient sensitivity oracle for isolating min-cuts, making use of the recent advances in the $(s,t)$-min-cut oracle constructions~\cite{BaswanaBP22,BaswanaBR25,AhiCPPS26,ChoudharyKS26}.

\subsection{Our Contributions}

We answer the above question in a multitude of ways, by designing the first such oracles (\Cref{theorem:isolating-FT,thm:main-isolating}) handling an arbitrary $f$ number of edge updates in various settings. 
We also study the problem landscape when we are only interested in cuts up to a small value $c > 0$, obtaining a sensitivity oracle for $c$-bounded isolating min-cuts under edge deletions.


\begin{table}[htbp]
\centering
\renewcommand{\arraystretch}{1.2}
\begin{tabular}{lccc}
\toprule
\textbf{Update} & \textbf{Space} & \textbf{Query Time} & \textbf{Reference} \\
\midrule
$f$ Insertions + Failures & $poly(f) \cdot\TildeO\bigl(|T|n^2\bigr)$ & $\TildeO(f^{3\omega+1})$ & \Cref{theorem:isolating-FT} \\
$f$ Failures & $2^{O(f)} \cdot \TildeO\bigl(n + (n-|T|)^2\bigr)$ & $\TildeO(f^{3\omega+1})$ & \Cref{thm:main-isolating} \\
$f$ Failures & $2^{poly(f, c)} \cdot \TildeO(n)$ & $2^{poly(f, c)} \cdot \TildeO(1)$ & \Cref{thm:deletions-bounded-isolating} \\
\bottomrule
\end{tabular}
\vspace{0.5em}
\caption{Summary of our sensitivity and fault-tolerant oracles for Isolating minimum cuts.}
\label{tab:isolating_summary}
\end{table}

\paragraph{Application: Steiner Min-Cuts} 
Consider the following problem statement:

\begin{question}
    Given an unweighted undirected graph $G$, a vertex set $S$, and a parameter $f$, construct a sensitivity oracle which, on a queried set $U$ of at most $f$ edges, returns the value of $S$-Steiner min-cut in $G +U$.
\end{question}

For the above problem, only recently has there been progress for $f \leq 2$ by Bhanja~\cite{Bhanja24, Bhanja25}. As mentioned in \cite{Bhanja25}, the problem of designing compact and efficient oracles for Steiner minimum cuts was open for $f \geq 3$. The results for $f \leq 2$ case have mostly been through structural analysis of cuts, be it for $(s,t)$-min-cuts~\cite{BaswanaBP22} using the DAG structure of Picard and Queyranne~\cite{PicardQ82}, global and Steiner min-cuts~\cite{Bhanja24, Bhanja25} using the cactus structure of Dinic, Karzanov and Lomonosov~\cite{DinicKL76} and its generalization to Steiner min-cuts using connectivity carcass of Dinitz and Vainshtein~\cite{DinitzV94, DinitzV00}, whose complete proof of correctness was given recently by Baswana and Pandey~\cite{BaswanaP25}.

{\bf Bypassing the current barriers}: Analysis of such structures becomes difficult beyond two edge updates (i.e., when $f \geq 3$), and hence the literature is limited to $(s,t)$-min-cuts: For smaller cuts, \cite{AhiCPPS26} used powerful recent techniques like flow augmentation~\cite{KimKPW24, KimKPW25}; For larger min-cut values, \cite{ChoudharyKS26} took an algebraic route to finally settle the case of $(s, t)$-min-cut oracles, and also used it to give the first sensitivity oracle for global min-cuts handling $f \geq 3$ updates in bounded polynomial space and near-constant query time\footnote{Note that the results of \cite{AhiCPPS26, ChoudharyKS26} work for directed graphs as well, but we limit our discussions only for undirected graphs}. However, to the best of our knowledge, corresponding algebraic analogues for Steiner min-cuts are not known to exist, which indicates the potential barrier in designing compact and efficient sensitivity oracles for Steiner min-cuts. 
We overcome this barrier by leveraging the existing $(s,t)$-min-cut oracles for the Steiner min-cut setting as well, accomplished by constructing the first sensitivity oracles for isolating min-cuts (see \Cref{tab:isolating_summary}).

We demonstrate the use case of such isolating min-cut oracles by designing the first sensitivity oracle for $S$-Steiner min-cut, handling an arbitrary $f$ number of edge updates, both in the arbitrary Steiner min-cut and $c$-bounded Steiner min-cut setting (\Cref{theorem:Steiner-sensitivity-oracles-insertionDeletion-unbounded,theorem:Steiner-sensitivity-oracles-insertionDeletion-bounded,theorem:Steiner-sensitivity-oracles-deletion-unbounded,theorem:Steiner-sensitivity-oracles-deletion-bounded}).

\begin{table}[htbp]
\centering
\renewcommand{\arraystretch}{1.2}
\begin{tabular}{lccc}
\toprule
\textbf{Update} & \textbf{Space} & \textbf{Query Time} & \textbf{Reference} \\
\midrule
$f$ Insertions + Failures & $poly(f) \cdot \TildeO\bigl(|S|n^2\bigr)$ & $\TildeO(poly(f))$ & \Cref{theorem:Steiner-sensitivity-oracles-insertionDeletion-unbounded} \\
$f$ Insertions + Failures & $poly(f, c) \cdot \widetilde{O}(n^2)$ & $\widetilde{O}(poly(f, c))$ & \Cref{theorem:Steiner-sensitivity-oracles-insertionDeletion-bounded} \\
$f$ Failures & $2^{O(f)} \cdot \TildeO(n^2)$ & $\TildeO(poly(f))$ & \Cref{theorem:Steiner-sensitivity-oracles-deletion-unbounded} \\
$f$ Failures & $ 2^{poly(f, c)} \cdot \widetilde{O}(n)$ & $2^{poly(f, c)} \cdot \widetilde{O}(1)$ & \Cref{theorem:Steiner-sensitivity-oracles-deletion-bounded} \\
\bottomrule
\end{tabular}
\vspace{0.5em}
\caption{Summary of our sensitivity and fault-tolerant oracles for Steiner minimum cuts.}
\label{tab:Steiner_summary}
\end{table}

Our oracle is the first one that outputs exact Steiner min-cut under multiple edge updates while
having reasonable size and query time bounds.
Although optimizing the space complexity is still open, but even polynomially bounded space oracles (while maintaining efficient query times) were not known beforehand.  
We hope that the sensitivity version can also lead to further interesting data structures, for example, a sensitivity oracle for Gomory-Hu Tree.

\paragraph{Lower Bounds} We prove a space lower bound of $\Omega(n + (n-|S|)^2)$ for dual fault-tolerant $S$-Steiner min-cut oracle, which reports the $S$-Steiner min-cut value after two edge failures (\Cref{theorem:2ft-Steiner-lb}). This slightly improves on the existing $\Omega((n - |S|)^2)$ lower bound for the same by \cite{Bhanja25}. This space lower bound  of $\Omega(n + (n-|T|)^2)$ also carries over for dual fault-tolerant isolating min-cut oracle, which on failure of two edges reports the $t$-isolating min-cut value for all terminals $t \in T$ whose value has changed after updates (\Cref{theorem:2ft-isolated-lb}). We remark that this lower bound implies the optimality (tight up to polylog factors for constant f) of our deletion-only isolating min-cut oracle of \Cref{thm:main-isolating}, for an arbitrary number $f$ of edge deletions.

\subsection{Related Works}

\paragraph{Steiner cuts under updates}
For dual edge updates, Bhanja~\cite{Bhanja25} showed that any $S$-Steiner min-cut sensitivity oracle requires $\Omega((n-|S|)^2)$ space (which we strengthen to $\Omega(n + (n-|S|)^2)$ in \Cref{theorem:2ft-Steiner-lb}). 
In the distributed setting, Bhanja and Petruschka~\cite{BhanjaP25} recently made progress on the related problem of fault-tolerant labeling schemes for Steiner connectivity. 
On the structural front, Dinitz and Nutov~\cite{DinitzN95} extended the cactus representation of global
min-cuts to cuts of value $\lambda+1$.

\paragraph{Global min-cuts}
For any constant $c > 0$ up to $(\log n)^{o(1)}$, the fully dynamic algorithms of~\cite{JinS22, JinST24} yield a $c$-bounded global min-cut sensitivity oracle supporting both insertions and deletions, with $m^{1+o(1)}$ preprocessing time and space and $O_f(1)\cdot n^{o(1)}$ query time. The space complexity can be further reduced to $O_f\bigl((nc)^{1+o(1)}\bigr)$, using the Nagamochi-Ibaraki sparsifier~\cite{NagamochiI92}.

\paragraph{Connectivity preservers}
An alternative to oracles is a fault-tolerant connectivity preserver: a sparse subgraph $H \subseteq G$ that preserves the relevant cut values of the graph after any $f$ edge failures. For undirected graphs, the classic Nagamochi-Ibaraki sparsifier~\cite{NagamochiI92} consists of $O(kn)$ edges and preserves min-cut values up to a size $k$, for every pair of vertices. In the case of directed graphs, the landscape was paved by the fault-tolerant single-source reachability preserver of Baswana, Choudhary and Roditty~\cite{BaswanaCR16}, which was then extended to fault-tolerant single-source $k$-bounded connectivity preserver by Bansal, Choudhary, Dhanoa and Wardhan~\cite{BansalCDW24}.

\section{Preliminaries}
\paragraph{Minimal Cut, Global Cut:} Given a connected, undirected and unweighted graph $G = (V, E)$, a {\em cut} is defined as a collection of edges whose removal disconnects the graph. This is also referred to as a {\em global} cut. A {\em minimal} (global) cut $C$ is the minimal set of edges required to disconnect a graph, i.e., $G - C$ is disconnected and for all $C' \subset C$, the graph $G - C'$ remains connected. For the rest of this work, we will only work with {\em minimal} cuts, and for sake of convenience, just refer to them as cuts. 

\paragraph{$(s,t)$-Cut:} An $(s,t)$-cut is the minimal set of edges whose removal disconnects the vertices $s$ and $t$. It is well known that the notion of $(s,t)$-cuts is equivalent to $(S,T)$-cuts ($\emptyset \subseteq S, T\subseteq V$), where we disconnect all the vertices of $S$ from all vertices of $T$ and henceforth, all our notations and discussions about $(s,t)$-cuts will carry over for $(S,T)$-cuts as well. 

\paragraph{Steiner Cut:} Given a set $S \subseteq V$, an $S$-Steiner cut refers to a minimal set $C \subseteq E$ such that there exist vertices $u, v \in S$ where $u$ is disconnected from $v$ in the graph $G - C$. It can be seen that the notion of $S$-Steiner-cut corresponds to $(s,t)$-cut and global cut if we define $S = \{s,t\}$ and $S = V$ respectively. Hence, Steiner cuts generalize the notion of global and $(s,t)$-cuts. Here on, if the set $S$ is clear from the context, we will refer to the $S$-Steiner cut as just Steiner cut.

\paragraph{Representing cuts as vertex partitions:} It can be easily observed that a cut $C$ (either $(s,t)$, global or Steiner) in the graph $G$ induces exactly two connected components in the graph $G - C$. Furthermore, the cut $C$ is precisely the set of edges whose endpoints lie in distinct components. For a set $X$ such that $\emptyset \subsetneq X \subsetneq V$, we define $\delta_G(X)$ as the set of edges in $G$ whose exactly one endpoint lies in $X$ (hence the other endpoint lies in $\Xbar$, i.e., the complement of $X$). Hence, a cut $C$ can alternatively be represented through a vertex set $X_C$ (or the set $\Xbar_C$), where $\delta_G(X_C) = C = \delta_G(\Xbar_C)$.
Furthermore, whenever we define the vertex partition for an $(s,t)$ cut by a set $(X, \Xbar)$, we will implicitly assume that $s \in X$.

\paragraph{$(s,t)$-Min-Cut, Steiner Min-Cut:} The value of a cut $C$ is defined as the cardinality of the set $C$. An $S$-Steiner min-cut refers to an $S$-Steiner cut with minimum value. 
For a set $S \subseteq V$ in the graph $G$, we define $\mu_G(S)$ as the value of the $S$-Steiner min-cut of $G$. 
For the special case when $S = \{s,t\}$ (i.e., $(s,t)$-min-cut), we refer to its values as $\mu_G(s,t)$ for the sake of convenience.

\paragraph{Nearest, Farthest Min-Cut:} An $(s,t)$-min-cut $C^*$ is said to be the {\em nearest} $(s,t)$-min-cut if for each $(s,t)$-min-cut $C$ we have $X_{C^*}\subseteq X_C$. We denote such a $C^*$ with $\NMC_G(s,t)$. Similarly, a {\em farthest} $(s,t)$-min-cut $C^*$ has the property that $X_{C^*}\supseteq X_C$, where $s$ lies in both $X_{C^*, }, X_C$.

\begin{lemma}[NMC membership test]
\label{lemma:nmc-test}
Let $H$ be a graph with source $s$ and sink $z$, let $\lambda$ denote the
$(s,z)$-min-cut capacity, and let $v\notin\{s,z\}$. Then $v\in\NMC_H(s,z)$ if and only if the following holds:
$$  
  \lambda_{H+(v,z)}(s,z)=\lambda_H(s,z)+1.
$$
\end{lemma}
\begin{proof}
If $v\in\NMC_H(s,z)$, then $v$ lies in the source side of every minimum $(s,z)$-cut of $H$. Consequently, every minimum cut gains the new edge $(v,z)$, increasing its capacity by $1$. Since $\NMC_H(s,z)$ itself is a minimum cut and gains exactly this edge, the new minimum capacity is $\lambda_{H+(v,z)}(s,z)=\lambda_H(s,z)+1$.
Conversely, if $v\notin\NMC_H(s,z)$, then $\NMC_H(s,z)$ is a minimum cut of
$H$ not containing $v$; the new edge $(v,z)$ has both endpoints outside it,
so it does not cross the boundary and the cut still has capacity $\lambda_H(s,z)$ in
$H+(v,z)$. This proves that $\lambda_{H+(v,z)}(s,z)=\lambda_H(s,z)$.
\end{proof}

We drop the subscript $G$ in our notations if the graph $G = (V, E)$ is clear from the context. Furthermore, we denote by $V(E')$ the set of endpoints of edges $E' \subseteq E$. Now, we define the notion of isolating cuts introduced in \cite{LiP20}.

\begin{definition}[Minimal isolating cut]
\label{definition:minimal-isolating}
A set of edges $\mathcal{E}$ is said to be a \emph{minimal} isolating cut for $t_i$ if the removal of $\mathcal{E}$ disconnects $t_i$ from all other terminals $T \setminus \{t_i\}$ in $G$, and no proper subset of $\mathcal{E}$ disconnects $t_i$ from $T \setminus \{t_i\}$.
\end{definition}

\begin{definition}[$(\min+k)$ isolating cut]
\label{definition:min+k-isolating}
A set of edges $\mathcal{E}$ is said to be a $(\min+k)$ isolating cut for $t_i$ if $\mathcal{E}$ is an isolating cut for $t_i$ of size exactly $k$ more than the size of the minimum isolating cut for $t_i$ in $G$ (i.e., $|\mathcal{E}| = \lambda_i + k$), and $\mathcal{E}$ is a \textbf{minimal} isolating cut for $t_i$.
\end{definition}

\subsection{Isolating Min-Cuts}
Given a set $T \subseteq V$ of terminals (where $|T| \geq 2$) and a vertex $t \in T$, a {\bf $t$-isolating cut} for $T$ is a minimal isolating cut $(X, \Xbar)$ for $t$ in $G$, such that $t \in X$ and $T \setminus \{t\} \subseteq \Xbar$. A minimum $t$-isolating cut for $T$ is a $t$-isolating cut of minimum value, whose value is given by $\mu_{G}(t, T \setminus \{t\})$. 
If the set $T$ is clear from the context, then we denote it by just $\mu_G(t)$. Similarly, $\NMC\big(t, T \setminus \{t\}\big), \FMC\big(t, T \setminus \{t\}\big)$ are denoted by $\NMC(t), \FMC(t)$ respectively.

An {\bf isolating cut} for $T$ is a cut which is a $t$-isolating cut for some $t \in T$. A minimum isolating cut (also called isolating min-cut) for $T$ is a minimum value isolating cut, whose value we denote as $\mu_{G}^{iso}(T)$, which is equal to $\min_{t \in T} \mu_{G}\big(t, T \setminus \{t\}\big)$.

It was shown by Li and Panigrahi~\cite{LiP20} that an isolating min-cut for $T$ can be computed in poly-log many $(s,t)$-max-flow calls. 
The key to this result is the posi-modularity property of the cut function in undirected graphs, which says that for any cuts $(A, \overline{A})$ and $(B, \overline{B})$, the following inequality holds: $ |\delta(A)| + |\delta(B)| \geq |\delta(A \setminus B)| + |\delta(B \setminus A)|$. This enables an uncrossing property for isolating cuts, resulting in a linear size representation for a collection of $t$-isolating min-cuts over all $t \in T$, i.e., 
there exists a disjoint collection of sets $X_1, X_2, \dots, X_{|T|}$ such that for each $i \in [|T|]$, $(X_i, \Xbar_i)$ is a $t_i$-isolating min-cut for $T$. While the results of~\cite{LiP20} work for weighted graphs as well, we concern ourselves only with unweighted graphs throughout.

\begin{lemma}[\cite{LiP20}]
\label{lemma:regions}
For distinct terminals $t\ne t'$, the sets $\NMC_{H}(t)$ and
$\NMC_{H}(t')$ are disjoint.
\end{lemma}
\begin{proof}
Let $X=\NMC_{H}(t)$, $Y=\NMC_{H}(t')$ and assume on contrary that $X\cap Y\ne\emptyset$.
Since $X\cap T=\{t\}$ and $Y\cap T=\{t'\}$, the set $X\setminus Y$ is
isolating for $t$, and $Y\setminus X$ is isolating for $t'$. By
the posi-modularity of cuts in undirected graphs,
$$
  |\delta_H(X\setminus Y)|+|\delta_H(Y\setminus X)| \;\le\;
  |\delta_H(X)|+|\delta_H(Y)| \;=\; \mu_H(t)+\mu_H(t').
$$
Because each left-hand term is at least the corresponding minimum isolating cut capacity, both must be equalities. Consequently, $X\setminus Y$ is an isolating min-cut of $t$ properly contained in $X$, which contradicts the minimality of $\NMC_{H}(t)$.
\end{proof}

\subsection{All-pairs and $(s,t)$ Min-cut Sensitivity Oracles of \cite{ChoudharyKS26,AhiCPPS26}}
We will use the following sensitivity results of \cite{ChoudharyKS26,AhiCPPS26} in our constructions as a black box:

\begin{theorem}[\cite{ChoudharyKS26} All-pairs bounded flow oracle]
\label{theorem:FT-all-pairs-flow}
For an $n$-vertex directed graph $H$ and a flow bound $c$, an $f$-FT bounded flow sensitivity oracle can be built in $O((c n)^\omega)$ time and $O\bigl((cn)^2 \log n\bigr)$ space such that for any vertex pair $(s,t) \in V \times V$ and update set $U$ of at most $f$ edges, it reports the updated bounded capacity $\lambda^*=\min(c,\lambda_{H+U}(s,t))$ in $O\bigl((fc ^2)^\omega \log c\bigr)$ query time.
\end{theorem}

\begin{theorem}[\cite{ChoudharyKS26} $(s,t)$-max-flow oracle]
\label{theorem:FT-st-flow}
For an $n$-vertex directed graph $H$ with source $s$ and sink $t$, an $f$-FT max-flow sensitivity oracle can be built in $O((fn)^\omega)$ time and $O((fn)^2 \log n)$ space such that for any update set $U$ of at most $f$ edges, it reports the updated capacity $\lambda_{H+U}(s,t)$ in $\TildeO(f^{3\omega})$ query time with high probability.
\end{theorem}

As discussed in \cite{ChoudharyKS26}, note that the oracles of 
\Cref{theorem:FT-all-pairs-flow,theorem:FT-st-flow}
can also answer the following query in the same query time: For a queried vertex $v$ and a set of edges $F$, does $v$ belong to the set $\NMC_{G-F}(s,t)$?

We also make use of the following $f$-FT min-cut oracle of \cite{AhiCPPS26}:

\begin{theorem}[Theorem 1.5 of \cite{AhiCPPS26}]
For any $n$ vertex directed graph $G$ with an $(s,t)$-min-cut of size $\lambda$, there exists a $f$-fault-tolerant minimum cut oracle requiring  $O(2^{O(L^4 \log L)} n \log n)$  
space, where $L = \lambda + f$. This oracle can compute the size of the $(s,t)$-min-cut in the graph $G - F$, for any set $F$ of~$f$ edges, in  $O(2^{O(L^4 \log L)}\log n)$  
time. Furthermore, the oracle can report an $(s,t)$-min-cut in $G - F$ in an additional computation time of $O(fn)$.
\label{theorem:Ahi_etal-st-oracle}
\end{theorem}
%
%

\section{Technical Overview}
    
\paragraph{Isolating Min-Cut Algorithm of \cite{LiP20} and non-triviality in oracle setting}

The algorithm of~\cite{LiP20} is given in \Cref{alg:IsolatingMinCut}. On a high level, the algorithm first partitions the vertex set $V$ into $|T|$ sets (say $V_1, V_2, \dots, V_{|T|}$) using $\lceil \log |T| \rceil$ many max-flow calls to $G$. We will sometimes refer to these sets as regions. These regions are such that for each $t \in T$, the region $V_t$ preserves at least one $t$-isolating min-cut of $G$. 
Hence, the isolating min-cut value can be computed using the procedure from line~\ref{algline:min-all-terminal-mincut} onward. 

\begin{algorithm}[!ht]
\caption{$IsolatingMinCut(T)$}
\tcp{Reports the size of isolating min-cut for $T$, we assume $|T| \geq 2$}
\vspace{2 mm}

\ForEach{$i \in \big[ \lceil \log |T|\rceil \big ]$}{

    \ForEach{$v \in V$}{
        \If{$v \in \NMC_{G}(T_i^0, T_i^1)$}
        {
            Append $0$ to $s_v$ \;
        }
        \Else{
            Append $1$ to $s_v$ \;
        }
    }

}

\label{algline:all-terminal-mincut}
\ForEach{$t \in T$}{
    Initialize $V_t \gets \{v  \ | \ s_v = b_t\}, \ S_t = V \setminus V_t$ \;

    Define $G_t$ as the graph obtained from $G$ by contracting $S_t$ into a super-vertex $s_t$ \;
}

$\mu^{iso} \gets \displaystyle \min_{t \in T} \big( \mu_{G_t}(s_t, t)\big) $ \; \label{algline:min-all-terminal-mincut}


\textbf{Return} $\mu^{iso}$ \;

\label{alg:IsolatingMinCut}
\end{algorithm}

As for the time complexity, after the initial $\lceil \log |T| \rceil$ max-flow calls, in line~\ref{algline:min-all-terminal-mincut} of \Cref{alg:IsolatingMinCut} one needs to perform one $(s,t)$-min-cut computation each corresponding to the $|T|$ vertex sets and hence, perform $|T|$ $(s,t)$-min-cut calls. Since the vertex sets $V_i$ form a decomposition of $V$, the total time for these $|T|$ $(s,t)$-min-cut calls over these smaller instances together is bounded by at most 2 $(s,t)$-min-cut calls to $G$.

However, in our sensitivity oracle setting, a direct black-box substitution of $(s,t)$-min-cut sensitivity oracles into the isolating-cut algorithm does not suffice. This occurs because the $|T|$ $(s,t)$-min-cut calls in line~\ref{algline:min-all-terminal-mincut} of \Cref{alg:IsolatingMinCut} will result in a query time linearly dependent on $|T|$, which we want to avoid. 

To circumvent this, \Cref{cor:2f} comes to our rescue, which states that after $f$ edge updates, the value of minimum $t_i$-isolating cut changes for at most $2f$ terminals $t_i \in T$.  
These terminals are characterized by the Localization Lemma (\Cref{lemma:localization}). If restricted to just deletions (for better understanding), \Cref{lemma:localization} essentially states that for any $t \in T$, if the value of minimum $t$-isolating cut decreases on failure of a set $F$ of edges, then for any minimum $t$-isolating cut $X^*$ in the graph $G-F$, there is an edge $(u,v) \in F$ such that $u \in X^*, v \notin X^*$. Combining this observation with \Cref{lemma:regions} gives the desired result. 

However, a query phase procedure to efficiently identify these $2f$ terminals still needs to be developed. For this, we deploy logarithmic many calls of the $(s,t)$-min-cut sensitivity oracle of Choudhary, Kumar and Saggi~\cite{ChoudharyKS26},
and use the properties of nearest min-cuts to guide us in identifying the terminal vertex partitions, for which the isolating min-cut values can get affected by the partitions induced by these $\log |T|$ $(s,t)$-min-cut calls. This leads to the localization oracle (\Cref{thm:localization-oracle}). After identifying in query phase the (at most $2f$) terminals $t_i \in T$ for which the $t_i$-isolating min-cut value can potentially change, we just query the corresponding $(t_i, T \setminus \{t_i\})$-min-cut value in the updated graph, making use of \Cref{theorem:FT-st-flow}. This leads to an efficient sensitivity oracle for isolating min-cuts (\Cref{theorem:isolating-FT}).

\paragraph{Reducing space complexity for deletions-only setting}
Observe that the bottleneck term of $O(f^2 |T| (n-|T|)^2)$ in the space complexity of \Cref{theorem:isolating-FT} was the result of storing the $(t_i, T \setminus \{t_i\})$-min-cut sensitivity oracle for each terminal $t_i \in T$.

However, if only (at most $f$) edge deletions are allowed, then for a terminal $t_i \in T$ such that $\mu_G(t_i, T \setminus \{t_i\}) = \lambda_i$, we note that only the minimal $t_i$-isolating cuts of capacity up to $\lambda_i + f$ can reduce the $t_i$-isolating cut after $f$ edge deletions (\Cref{lem:containment}). Hence, we define the cut envelope $\A_i$ for a terminal $t_i$ as the union of all valid minimal isolating cuts for $t_i$ of capacity at most $\lambda_i + f$. Now, for each terminal $t_i \in T$, we need not construct $(t_i, T \setminus \{t_i\})$-min-cut oracle over the whole graph $G$, but can instead initialize it only the induced subgraph over the vertex set $\A_i$. Doing so reduces the space complexity to $\sum_{i: t_i \in T} \TildeO(f^2|\A_i|^2)$, while the query time remains the same. For bounding this term, the following novel bound comes to our aid: Each vertex $v \in V$ can appear in at most $2^{O(f)}$ distinct $\A_i$'s (\Cref{lem:intersection}, this can also be interpreted as a generalization of 3-star lemma of \cite{DinitzV00}). So, $\sum_{i: t_i \in T} |\A_i| = 2^{O(f)} n$ (\Cref{cor:space}) and hence, $\sum_{i: t_i \in T} \TildeO(f^2|\A_i|^2)$ is bounded by $2^{O(f)} \cdot \TildeO(n^2)$. A finer calculation of this bound yields \Cref{thm:main-isolating}.


\paragraph{Moving from Isolating to $S$-Steiner Min-Cuts} It is well-known that using the folklore idea of sampling vertices of $S$ at multiple rates, one can reduce Steiner min-cut problem to isolating min-cut. The same idea carries over to sensitivity oracles as well, allowing us to obtain novel bounds for $S$-Steiner min-cuts, over multiple parameter regimes (\Cref{theorem:Steiner-sensitivity-oracles-deletion-bounded,theorem:Steiner-sensitivity-oracles-deletion-unbounded,theorem:Steiner-sensitivity-oracles-insertionDeletion-bounded,theorem:Steiner-sensitivity-oracles-insertionDeletion-unbounded}).


\section{An $f$-Sensitivity Isolating Min-Cut Oracle with $\TildeO(|T|f^2n^2)$ Space}

We present in this section an $f$-sensitivity oracle for isolating min-cuts that takes $\TildeO\big(|T|f^2n^2\big)$ space and has $\TildeO\big(f^{3\omega+1}\big)$ query time.

First, we localize the impact of an update by proving that any update set $U$ of size at most $f$ alters the isolating min-cut of at most $2f$ terminals, and further show that this affected set is computable in
$\TildeO\big(f^{3\omega+1}\big)$ time. We then augment our
construction to report the exact updated capacities.

\begin{lemma}[Localization]
\label{lemma:localization}
Let $t\in T$ and $U=(I,F)$ be an update set. If $\NMC_{G-F}(t)\cap V(F) = \emptyset$ and
$\NMC_{G}(t)\cap V(I) = \emptyset$, then $\mu_{G+U}(t)=\mu_G(t)$.
\end{lemma}
\begin{proof}
Let $X=\NMC_{G-F}(t)$. Since no edge of $F$ has an endpoint in $X$, no
edge of $F$ crosses $\delta_G(X)$. Adding back the edges of $F$ does not alter the boundary of $X$, and thus $|\delta_{G-F}(X)|=|\delta_G(X)|$. As $X$
is a valid isolating cut for $t$ in $G$, we have:
$$
  \mu_G(t)\;\le\;|\delta_G(X)|\;=\;|\delta_{G-F}(X)|\;=\;\mu_{G-F}(t)\;\le\;\mu_G(t).
$$
Thus, $\mu_{G-F}(t)=\mu_G(t)$, implying $X$ is an isolating min-cut in $G$. 
Furthermore, $\NMC_{G}(t) = X$. If not, $\NMC_{G}(t) \subsetneq X$ would also lack endpoints of $F$ and remain a strictly smaller min-cut in $G-F$, contradicting that $X$ is the \emph{nearest} min-cut in $G-F$.

Since $\NMC_{G}(t)\cap V(I)$ is empty and $\NMC_{G}(t) = X$, no edge of $I$ has an endpoint in $X$. Thus, no inserted edge crosses $\delta(X)$, so $X$ retains its exact capacity $\mu_G(t)$ in $G+U$. This proves the claim.  
\end{proof}

\begin{corollary}
\label[corollary]{cor:2f}
At most $2f$ terminals satisfy $\mu_{G+U}(t)\ne\mu_G(t)$.
\end{corollary}
\begin{proof}
Let $U=(I,F)$.
By \Cref{lemma:localization}, each  terminal $t$ with $\mu_{G+U}(t)\ne\mu_G(t)$ satisfies that an endpoint of $F$
lies in $\NMC_{G-F}(t)$ or an endpoint of $I$ lies in $\NMC_{G}(t)$. By
\Cref{lemma:regions}, the nearest isolating min-cuts are pairwise disjoint in $G-F$, and they are likewise pairwise disjoint in $G$. Consequently, distinct terminals claim mutually disjoint endpoints within each case. Since the total number of update endpoints across both sets is at most $|V(F)|+|V(I)|\le 2f$, we obtain an upper bound of at most $2f$ affected terminals.
\end{proof}

\subsection{Localization oracle}
We now consider the problem of identifying which terminal's nearest isolating min-cut contains a given update endpoint $v \in V(F)$. A naive brute-force approach would test $v \in \NMC_{G-F}(t)$ for every $t \in T$ individually, resulting in an expensive $\Omega(|T|)$ query time per vertex. To overcome this and achieve logarithmic dependence on the number of terminals, we perform a binary search using bipartitions of $T$. This efficient search leverages the following property of isolating nearest min-cuts established in the work of \cite{LiP20}.

\begin{lemma}[\cite{LiP20}]
\label{lemma:split}
Let $(X,Y)$ be a bipartition of $T$ and let $N$ be the source side of any
minimum $(X,Y)$-cut in $H$. Then
$\NMC_{H}(t)\subseteq N$ for every $t\in X$, and
$\NMC_{H}(t)\cap N=\emptyset$ for every $t\in Y$.
\end{lemma}

\begin{proof}
We first consider the case $t \in X$.
Let $R = \NMC_{H}(t)$. The union $R \cup N$ remains a valid $(X,Y)$-cut, meaning $|\delta_H(R \cup N)| \ge |\delta_H(N)|$. By sub-modularity, 
$$
  |\delta_H(R \cup N)| + |\delta_H(R \cap N)| \;\le\; |\delta_H(R)| + |\delta_H(N)|.
$$
This forces $|\delta_H(R \cap N)| \le |\delta_H(R)| = \mu_H(t)$. Since $R \cap N$ isolates $t$, it must be an isolating min-cut. By the minimality of the nearest min-cut $R$, we have $R \subseteq R \cap N$, implying $R \subseteq N$.

Similarly, it can be shown that if $t \in Y$, then $\NMC_{H}(t) \subseteq V\setminus N$, which in turn implies $\NMC_{H}(t) \cap N = \emptyset$.
\end{proof}

\paragraph{Preprocessing.} We now describe the preprocessing phase of our localization oracle.
Label the terminals with distinct binary strings of length
$\lceil\log_2|T|\rceil$, writing $b_t$ to denote the label of $t$. For each bit index $i\in[1, \lceil\log_2|T|\rceil]$, let
$$
  X_i=\{t\in T \mid i^{th}\text{ index of $b_t$ is }0\},\qquad Y_i=T\setminus X_i.
$$
Let $H_i$ be the $n$-vertex graph obtained by merging $X_i$ into a dummy source $x_i$ and $Y_i$ into a dummy sink $y_i$. We build an $(f{+}1)$-sensitivity $(x_i,y_i)$-min-cut oracle (\Cref{theorem:FT-st-flow}) on each instance $H_i$. We store the $\lceil\log_2|T|\rceil$ baseline min-cut values of these instances, and also the map
$v\mapsto t$ with $v\in\NMC_{G}(t)$, computed once and stored in $O(n)$ space.

By \Cref{theorem:FT-st-flow}, the $\lceil\log_2|T|\rceil$ instances require
$O\bigl((fn)^\omega\log|T|\bigr)$ preprocessing time and since each graph $H_i$ has $n - |T| + 2$ vertices, the total space of the oracle is 
$O\bigl(n + f^2 (n - |T| + 2)^2\log n\log|T|\bigr)$. For notational convenience, we write the space equivalently as 
$\TildeO\bigl(n + f^2 (n - |T|)^2\bigr)$.

\paragraph{Query.}
Given an update set $U=(I,F)$, the localization query constructs the candidate set $J$ of affected terminals in two phases. First, for the inserted edges, we use the precomputed mapping to instantly identify any terminal $t$ whose nearest isolating min-cut in $G$ contains an endpoint $v \in V(I)$, and we add all such terminals to $J$. Second, for the deleted edges, we must determine if an endpoint $v \in V(F)$ lies in the nearest isolating min-cut of some unknown terminal in $G-F$. By \Cref{lemma:split}, a vertex can lie in the nearest isolating min-cut of a terminal $t$ \emph{only if} it aligns with $t$'s partition in all $\lceil\log_2|T|\rceil$ nearest minimum $(x_i, y_i)$-cuts. Thus, while we cannot directly check membership in $\NMC_{G-F}(t)$, we can safely compute an over-estimate (a superset) of the affected terminals by reconstructing a candidate binary label bit-by-bit. For each bit index $i$, we test whether $v$ belongs to the nearest minimum $(x_i, y_i)$-cut in the $i$-th split instance $H_i-F$. To verify this membership, we check if adding the edge $(v, y_i)$ increases the minimum $(x_i, y_i)$-cut capacity from its baseline under deletions $F$. If the capacity increases, $v$ lies on the $X_i$ side of the cut, so we set the $i$-th bit to $0$; otherwise, we set it to $1$. Finally, if the assembled binary string matches the label $b_t$ of an existing terminal $t \in T$, we add $t$ to $J$.

\begin{algorithm}[!ht]
\setstretch{1.15}
\caption{\textsc{Localize}$\big(U=(I,F)\big)$}
\label{alg:localize}
\tcp{Returns a candidate set $J\subseteq T$ of size $|J| \le 2f$, containing all terminals whose isolating min-cut capacity may differ from their baseline.}
$J\gets \{\,t \in T \mid V(I)\cap\NMC_{G}(t) \neq \emptyset\,\}$.\\
\ForEach{\textnormal{vertex} $v\in V(F)$}{
  Initialize a $\lceil\log_2|T|\rceil$-bit binary string $b$.\\
    \ForEach{\textnormal{bit index} $i\in \{1,2,\ldots,|b|\}$}{
      Compute $\lambda_{H_i-F}(x_i,y_i)$ and $\lambda_{H_i-F+(v,y_i)}(x_i,y_i)$ using the $(x_i, y_i)$-max-flow sensitivity oracle for $H_i$.\\
      Set the $i$-th bit of $b$ as $0$ if $\lambda_{H_i-F+(v,y_i)}(x_i,y_i) > \lambda_{H_i-F}(x_i,y_i)$, else $1$.
    }
    \If{$\exists t\in T$ \textnormal{whose assigned label} $b_t$ \textnormal{satisfies} $b_t=b$}{
      Add $t$ to $J$.
    }
}
\Return $J$
\end{algorithm}

\begin{lemma}
\label{lemma:localize-correct}
Algorithm \textsc{Localize} returns a set $J$ with $|J|\le 2f$ such that
$\mu_{G+U}(t)=\mu_G(t)$, for each $t\notin J$.
\end{lemma}
\begin{proof}
By \Cref{lemma:localization}, any terminal $t$ with $\mu_{G+U}(t) \ne \mu_G(t)$ must have $\NMC_G(t) \cap V(I) \neq \emptyset$ or $\NMC_{G-F}(t) \cap V(F) \neq \emptyset$. The algorithm initializes $J$ with all terminals satisfying the first condition. 

For the second condition, suppose an endpoint $v \in V(F)$ lies in $\NMC_{G-F}(t)$ for some terminal~$t$. By \Cref{lemma:nmc-test}, the capacity inequality $\lambda_{H_i-F+(v,y_i)}(x_i,y_i) > \lambda_{H_i-F}(x_i,y_i)$ evaluates to true if and only if $v$ lies in the nearest minimum $(x_i,y_i)$-cut of $H_i-F$. By \Cref{lemma:split}, this nearest minimum cut entirely contains the terminals in $X_i$ and is disjoint from those in $Y_i$. Thus, the inequality holds if and only if $t \in X_i$, which guarantees that the algorithm sets the $i$-th bit of $b$ to exactly match $i^{th}$-bit of $b_t$. Over all $i$, the string  evaluates to $b=b_t$, and $t$ is added to $J$. If $v \notin \NMC_{G-F}(t)$ for any terminal, the assembled string $b$ corresponds to an arbitrary terminal. Thus, all terminals violating the hypothesis of \Cref{lemma:localization} are captured, ensuring $\mu_{G+U}(t)=\mu_G(t)$ for all $t\notin J$. 

The upper bound $|J|\le 2f$ follows directly from \Cref{cor:2f}, as each of the at most $2f$ update endpoints contributes at most one terminal to the affected set. 
\end{proof}

To bound the query time of \textsc{Localize}, observe that the algorithm evaluates at most $2f$ endpoints in $V(F)$, performing exactly one sensitivity oracle queries per endpoint across the $\lceil\log_2|T|\rceil$ split instances. Since each individual query takes $\TildeO(f^{3\omega})$ time, the total query time is bounded by $\TildeO(f^{3\omega+1})$. Combining this with the preprocessing bounds, we conclude with the following theorem.

\begin{theorem}[Localization oracle]
\label{thm:localization-oracle}
Let $G$ be an undirected graph on $n$ vertices with terminal set $T$, and let $f$ be a parameter. There is an $f$-sensitivity oracle occupying 
$\TildeO\bigl(n + f^2 (n - |T|)^2\bigr)$ 
space, built in $O\bigl((fn)^\omega\log|T|\bigr)$ time, which given any
update set $U$ with $|U|\le f$ returns in $\TildeO(f^{3\omega+1})$
time a set $J$ of size at most $2f$ such that $\mu_{G+U}(t)=\mu_G(t)$ for every $t\notin J$.
\end{theorem}

\subsection{From localization to an isolating min-cut oracle}

\Cref{thm:localization-oracle} successfully identifies the terminals that may have
changed, but not their exact updated capacities. To report these exact values, our overall preprocessing phase constructs and stores the localization oracle alongside an $f$-sensitivity $\bigl(t,T\setminus t\bigr)$-min-cut oracle for each individual terminal $t\in T$. For a given terminal $t$, this oracle is built on a modified graph where all other terminals $T\setminus t$ are contracted into a single sink $\bar t$ (note that this modified graph has $n - |T| + 2$ vertices).  We additionally store the baseline isolating min-cut capacities $\mu_G(t)$ for all $t \in T$.

Given a query update set $U$, we first compute the candidate set $J$ using the \textsc{Localize} algorithm in $\TildeO(f^{3\omega+1})$ time. Then, for each terminal $t \in J$, we query its $t$-specific oracle with the update set $U$, which directly yields the exact updated capacity $\mu_{G+U}(t)$. 

\begin{algorithm}[!ht]
\caption{\textsc{Isolating-Min-Cut-Query}$\bigl(U=(I,F)\bigr)$}
\label{alg:report}
\tcp{Returns a set of pairs $\bigl(t,\mu_{G+U}(t)\bigr)$ for all terminals whose isolating min-cut capacity differ from their baseline capacity $\mu_G(t)$.}
$J\gets \textsc{Localize}(U)$\\
$\Gamma\gets\emptyset$\\
\ForEach{\textnormal{terminal} $t\in J$}{
  Compute $\mu_{G+U}(t)$ by querying the $f$-sensitivity $(t,\bar t)$-min-cut oracle with update set $U$.\\
  Add $\bigl(t,\mu_{G+U}(t)\bigr)$ to $\Gamma$ if $\mu_{G+U}(t)\neq \mu_{G}(t)$.
}
\Return $\Gamma$
\end{algorithm}

The total preprocessing cost is bounded by the $\lceil\log_2|T|\rceil$ split instances (\Cref{thm:localization-oracle}) and the $|T|$ terminal-specific oracles (\Cref{theorem:FT-st-flow}). Including the $O\bigl(n+|T|\bigr)$ overhead for storing the precomputed mapping and baseline capacities, the overall space is 
$O\bigl(|T| \cdot f^2(n - |T| + 2)^2\log n \log |T|\bigr)$, which we write succinctly as $\TildeO\bigl(f^2 n + f^2|T| \cdot (n - |T|)^2\bigr)$. Furthermore, the preprocessing time is $O\bigl(|T| (fn)^\omega\bigr)$.

For the query complexity, the algorithm performs $O(f\log|T|)$ sensitivity oracle queries during \textsc{Localize}, followed by an additional $|J|\le 2f$ queries to the terminal-specific oracles to extract the exact updated capacities. Since each individual oracle query evaluates in $\TildeO(f^{3\omega})$ time, the total time to process an update set $U$ remains bounded by $\TildeO(f^{3\omega+1})$. We thus conclude with the following theorem:

\begin{theorem}[Isolating Min-Cut Sensitivity Oracle]
\label{theorem:isolating-FT}
Let $G$ be an undirected graph on $n$ vertices with terminal set $T$, and let
$f$ be a parameter. There is an $f$-sensitivity isolating min-cut oracle
occupying 
$\TildeO\bigl(f^2 n + f^2 |T| (n - |T| )^2\bigr)$ 
space, built in
$O\bigl((fn)^\omega |T|\bigr)$ time, which for any update set $U$
with $|U|\le f$ reports in $\TildeO(f^{3\omega+1})$ time a set
$\Gamma$ of at most $2f$ pairs $\bigl(t,\mu_{G+U}(t)\bigr)$ containing  the terminal $t$
for which $\mu_{G+U}(t)\ne\mu_G(t)$.
\end{theorem}

\section{An $f$-FT Isolating cuts Oracle for small $f$}
In this section, we present an $f$-Fault-Tolerant ($f$-FT) oracle for isolating minimum cuts, for small number of failures. Let $G=(V,E)$ be an undirected graph with unit capacities, and let $T=\{t_1,\dots,t_k\}$ be the set of terminals. 

For a terminal $t_i \in T$, let $\lambda_i$ be the minimum capacity of a cut isolating $t_i$ from all other terminals. We define the cut envelope $\A_i$ of terminal $t_i$ as the union of all valid minimal isolating cuts for $t_i$ of capacity at most $\lambda_i + f$. Formally, this is given by the equation:
$$
\A_i = \bigcup \left\{ A \subset V \;\middle|\; \ A \text{ is a minimal isolating cut of } t_i \text { in } G \text{ of capacity at most }\lambda_i + f \right\}.
$$

An important property of these cut envelopes is that a single vertex does not belong to too many of them. We state this as a lemma below, deferring the mathematical proof to \Cref{sec:bound}.

\begin{lemma}[Intersection Bound]
\label{lem:overlap}
For any vertex $v \in V$, the size of the set $\I_v = \{i \ | \ v \in \A_i\}$, i.e. 
 the number of cut envelopes $\A_i$ containing $v$, 
is at most $\lceil2e^f\rceil$.
\end{lemma}

\begin{corollary}
\label[corollary]{cor:space}
The sum of the sizes of all cut envelopes is at most $|T| + \lceil2e^{f}\rceil(n - |T|)$.
\end{corollary}
\begin{proof}
By changing the order of summation, $\sum_{i=1}^k |\A_i| = \sum_{v \in V} |\{i : v \in \A_i\}|$. We can split this sum into terminals and non-terminals. By definition, any valid isolating cut for $t_i$ cannot contain any other terminal, meaning each terminal belongs to exactly one cut envelope (its own). For the non-terminals, \Cref{lem:overlap} bounds the overlap at $\lceil2e^f\rceil$. This yields a total sum of $|T| + \lceil2e^{f}\rceil(n - |T|)$.
\end{proof}

\subsection{Oracle Preprocessing}

We first construct the localization oracle of \Cref{thm:localization-oracle}. 
Then, for each terminal $t_i$ we compute the set $\A_i$ using the following lemma:

\begin{lemma}
\label{lemma:envelopes}
For any terminal $t_i\in T$ and $f \geq 1$, the set $\A_i$ is computable in  $O\left(f m (\lambda_i + f)^f \right)$ time.
\end{lemma}

\begin{proof}
We generalize the branching algorithm for farthest min-cuts \cite{CyganFKLMPPS15_book} (Theorem 8.13). Consider a recursive algorithm \textsc{FindCuts}$(G', S, F)$, initially called with $G' = G$, $S = \{t_i\}$, and a maximum $t_i$-$\bar{t}_i$ flow $F$ of value $\lambda_i$ such that at each recursive step:
\begin{enumerate}
\item Given flow $F$, we first identify the farthest $(S,\bar{t}_i)$-min-cut $R$ in $G'$ (i.e., vertices not reaching $\bar{t}_i$ in the residual graph). If its capacity is greater than $\lambda_i + f$, we halt this branch.
\item Update $\A_i$ by taking its union with $R$.
\item Finally, for each $e = (u,v) \in \delta_{G'}(R)$, recursively call \textsc{FindCuts}$(G'_{(v,S)}, S \cup \{v\}, F_{new})$, where $G'_{(v,S)}$ is formed by adding an infinite-capacity edge $(t_i,v)$. Also compute the updated max-flow via augmentating paths in the residual graph.
\end{enumerate}

As shown in \cite{CyganFKLMPPS15_book}, this procedure enumerates all farthest $(t_i,\bar{t}_i)$ cuts of size at most $\lambda_i + f$ in $G$. Computing the initial flow takes $O(\lambda_i m)$ time. Merging the head $v$ of a cut edge into $S$ strictly increases the min-cut size by at least $1$. Since the base cut is $\lambda_i$, the recursion depth is bounded by $f$. The branching factor at any node is $|\delta_{G'}(R)| \le \lambda_i + f$, yielding a search tree of $O((\lambda_i + f)^f)$ nodes. At each node, we do not recompute the max flow from scratch. Since the cut capacity increases by at most $f$ over any root-to-leaf path, finding the required augmenting paths takes at most $O(f m)$ time via standard residual graph traversal. Identifying $R$ requires $O(m+n)$ time. Thus, each node is processed in $O(f m)$ time, yielding the bound $O\left( \lambda_i m + f m (\lambda_i + f)^f \right)$. For $f \geq 1$, this simplifies to $O\left(f m (\lambda_i + f)^f \right)$.
\end{proof}

While marking $x\in\A_i$ we append $i$ to its
membership list $\I_x$, producing all lists $\{\A_i \ | \ t_i \in T\}$ in $2^{O(f)}n$ total space
(\Cref{cor:space}).

\medskip

\begin{algorithm}[H]
\caption{Preprocessing Stage}
\label{alg:prep}
Construct the Localization oracle (\Cref{thm:localization-oracle}) over the terminal set $T$.\\
\For{each terminal $t_i \in T$}
{
  Compute the set $\A_i$ using \Cref{lemma:envelopes}.\\
  Build $H_i$ by merging $V\setminus\A_i$ into the super-node $\bar t_i$.\\
  Construct the $f$-FT $(t_i,\bar t_i)$-flow oracle (\Cref{theorem:FT-st-flow}) on
  $H_i$. \label{algline:ft-st-oracle}
}
\end{algorithm}

\medskip
From \Cref{lemma:envelopes}, computing the set $\A_i$ for a given $i$ requires $O\left(f m (\lambda_i + f)^f \right)$ time. Hence, computation of $\A_i$ for all possible $|T|$ values of $i$ takes $O\left(f km (\lambda_{max} + f)^f \right)$ time, where $\lambda_{max} = \max_i \lambda_i$ and $k = |T|$.

The localization oracle (\Cref{thm:localization-oracle}) is constructed in $O((fn)^{\omega} \log k)$ time and requires $\TildeO\bigl(n + f^2 (n - k)^2\bigr)$ space. By \Cref{cor:space}, the oracles on subgraphs $H_i$ are built in
$\sum_i O((f|\A_i|)^\omega \log k) \le 2^{O(f)}n^\omega \log k$ time and overall require
$\sum_i \TildeO(f^2(|\A_i|)^2) $ = $\TildeO\bigl(f^2 n + 2^{O(f)}(n-k)^2 \bigr)$ space. So, the total preprocessing
time is:
$$
O\left(f km (\lambda_{max} + f)^f \;+\;2^{O(f)}n^\omega \log k
\right)$$
and space required is:
$$
\TildeO\bigl(f^2 n + 2^{O(f)}(n-|T|)^2\bigr)
$$

\subsection{Query Algorithm}

Given a failure set $F$ with $|F|\le f$, the query proceeds in two steps:
identify the terminals whose isolating cut may have changed, then query only
their localized oracles. All other terminals retain their baseline value
$\lambda_i$.

\medskip

\begin{algorithm}[H]
\caption{Query($F$)}
\label{alg:query}
Initialize $T_{\text{aff}} \gets \textsc{Localize}(F)$ and the output set $\Gamma \gets \emptyset$\\

\For{each $t \in T_{\text{aff}}$}
{
  Compute $\mu_{H'_i}(t)$ (where $H'_i = H_i - F \cap E(H_i)$) by querying the oracle on $H_i$ with the failures $F \cap E(H_i)$. \\
  Add $\bigl(t,\mu_{H'_i}(t)\bigr)$ to $\Gamma$ if $\mu_{H'_i}(t)\neq \mu_{G}(t)$.
}
\Return $\Gamma$
\end{algorithm}

\medskip

The correctness of this query algorithm rests on a single containment: every cut
that can become optimal after $f$ failures lives inside the envelope.

\begin{lemma}[Envelope containment]
\label{lem:containment}
For any $F$ with $|F|\le f$ and any minimal isolating cut $A$ of $t_i$ in
$G\setminus F$ with $|\delta_{G\setminus F}(A)|\le\lambda_i$, we have
$A\subseteq\A_i$. In particular this holds for the optimal cut $A^\ast$.
\end{lemma}
\begin{proof}
Since at most $|F|\le f$ failed edges cross $A$,
$|\delta_G(A)|\le|\delta_{G\setminus F}(A)|+|F|\le\lambda_i+f$. Hence, $A$ is a minimal $(t_i, T \setminus \{t_i\})$ isolating cut of capacity at most $\lambda_i +f$. Hence, $A \subseteq \A_i$ by definition of $\A_i$.
\end{proof}

\begin{lemma}[Correctness]
\label{lem:query-correctness}
Algorithm~\ref{alg:query} returns the isolating min-cut capacity of every
terminal in $G\setminus F$.
\end{lemma}
\begin{proof}
Fix $t_i$ and let $A^\ast$ be its isolating min-cut in
$G\setminus F$. We show the $(t_i,\bar t_i)$ min-cut of
$H_i\setminus F$ equals $|\delta_{G\setminus F}(A^\ast)|$.

We first argue that the capacity of $(t_i,\bar t_i)$-min-cut of $H_i\setminus F$ is at most $|\delta_{G\setminus F}(A^\ast)|$.
By \Cref{lem:containment}, $A^\ast\subseteq\A_i$, so contracting
$V\setminus\A_i$ leaves $A^\ast$ and its boundary edges untouched. Thus, $A^\ast$
is a $(t_i, \bar t_i)$ cut in $H_i\setminus F$ of the same capacity.

Conversely, any $(t_i, \bar t_i)$ cut in $H_i$ excludes the super-node
$\bar t_i$, which contains all of $T\setminus\{t_i\}$; un-contracting yields
an isolating cut for $t_i$ in $G$ with identical boundary, hence identical
capacity in $G\setminus F$. So no cut of $H_i\setminus F$ can have capacity smaller than that of cut $A^\ast$.

Finally, if $i\notin T_{\text{aff}}$ then for every cut $A\subseteq\A_i$; its capacity is unchanged and $\Gamma[i]=\lambda_i$.
\end{proof}

\paragraph{Query complexity.}
Identifying $T_{\text{aff}}$ costs
$\TildeO(f^{3\omega+1})$ by
\Cref{thm:localization-oracle}, and this also bounds $|T_{\text{aff}}|$ by $2f$. Each of the
$|T_{\text{aff}}|$ oracle queries takes $\TildeO(f^{3\omega})$ time
(\Cref{theorem:FT-st-flow}), for a total query time of $\TildeO(f^{3\omega+1})$.

We conclude with the following theorem.

\begin{theorem}[$f$-FT Isolating Min-Cut Oracle]
\label{thm:main-isolating}
For an $n$-vertex undirected unit-capacity graph $G$ with $m$ edges and
terminal set $T$, an $f$-FT isolating min-cut sensitivity oracle can be built
in $\TildeO\left(f |T|m (\lambda_{max} + f)^f + 2^{O(f)}n^{\omega} \right)$ time and
$\TildeO\bigl(f^2n+2^{O(f)}(n-|T|)^2\bigr)$
space such that for any
failure set $F$ of at most $f$ edges, it reports the updated isolated
min-cut capacities of all terminals in $G\setminus F$ in total
$\TildeO(f^{3\omega+1})$
query time with high probability.
\end{theorem}

\subsection{Bounding the Intersection of Cut Envelopes}
\label{sec:bound}

We now provide the formal proof that a single vertex is contained in at most $\lceil2e^f\rceil$ minimal isolating cuts, which supports the structural bound in \Cref{lem:overlap}.

For each $i\in[1,k]$, let $A_i$ be a \emph{minimal isolating cut} for $t_i$ satisfying:
\begin{enumerate}
  \item $A_i \cap T = \{t_i\}$, and
  \item $|\delta(A_i)| \le \lambda_i + f$.
\end{enumerate}

Crucially, due to the minimality condition of $A_i$ (see \Cref{definition:minimal-isolating}), every vertex in $A_i$ must have a path to $t_i$ in the induced graph $G[A_i]$. If this were not the case, any disconnected isolated component could be removed from $A_i$ (moving its vertices to the sink side). Because $G$ is a connected graph, this removal would strictly decrease the number of cut edges, which directly contradicts the assumption that $A_i$ is a minimal cut.

\begin{lemma}
\label{lem:intersection}
For any vertex $v \in V$, the size of the index set $I_v:=\{i \mid v \in A_i\}$ is at most $\lceil2e^f\rceil$.
\end{lemma}

\begin{proof}
Assume without loss of generality that $I_v=[1,L]$. For any $x \in V$, define $S_x = I_x \cap [1,L]$, its level $\ell(x) = |S_x|$, and the nested level sets $B_j = \{x \mid \ell(x) \ge j\}$.  Note $B_1 = \bigcup_{i=1}^L A_i$ and $v \in B_L$.

For each $i \in [1,L]$, let $V_i = \{x \mid S_x = \{i\}\}$ be the set of vertices belonging exclusively to $A_i$. Because $V_i$ is a valid isolating cut for $t_i$, we have $|\delta(V_i)| \ge \lambda_i$. See \Cref{fig:overlap-bound} below.

\smallskip 

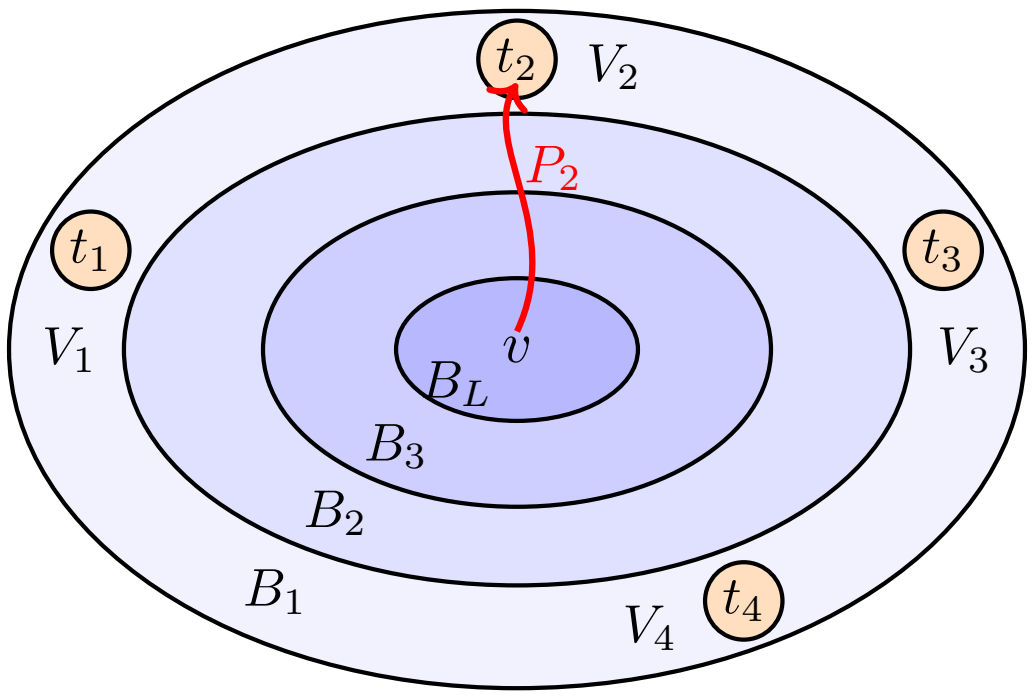
\begin{figure}[!ht]
\centering
\begin{tikzpicture}[scale=0.8]
\draw[thick, fill=blue!5]  (0,0) ellipse (4.2 and 2.8);
\draw[thick, fill=blue!12] (0,0) ellipse (3.25 and 1.95);
\draw[thick, fill=blue!19] (0,0) ellipse (2.1 and 1.3);
\draw[thick, fill=blue!28] (0,0) ellipse (1 and 0.59);
\node at (0,0) {$v$};
\node at (-.5, -0.28) {\small $B_{L}$};
\node at (-1, -.8) {\small $B_{3}$};
\node at (-1.5, -1.35) {\small $B_{2}$};
\node at (-2, -2) {\small $B_{1}$};
\foreach \ang/\lab in {160/1, 90/2, 20/3, -60/4}{
\begin{scope}[shift={({3.75*cos(\ang)},{2.4*sin(\ang)})}]
  \draw[thick, fill=orange!25] (0,0) circle (0.32);
  \node {\small $t_{\lab}$};
\end{scope}
}
\node at (-3.7, 0) {\small $V_1$};
\node at (0.8, 2.34) {\small $V_2$};
\node at (3.7, 0) {\small $V_3$};
\node at (1.1, -2.3) {\small $V_4$};
\draw[very thick, red, ->] (0,0.15) .. controls (0.4,1.0) and (-0.3,1.7) .. (0,2.2);
\node[red] at (0.3, 1.5) {\small $P_2$};
\end{tikzpicture}
\caption{Depiction of the nested sets $ B_1, \ldots, B_L$ and the isolating cuts $V_1,\ldots,V_L$, for $L=4$.}
\label{fig:overlap-bound}
\end{figure}

We first establish the following upper bound:
\begin{equation}
\label{eq:upper}
\sum_{i=1}^L |\delta(V_i)| + \sum_{j=3}^L |\delta(B_j)| \ \le \ \sum_{i=1}^L |\delta(A_i)| \ \le \
\sum_{i=1}^L \lambda_i + Lf.
\end{equation}

To verify the first inequality, consider an edge $e=(x,y)$ with $\ell(x) \ge \ell(y)$. This edge contributes exactly $|S_x \triangle S_y|$ to $\sum_{i=1}^L |\delta(A_i)|$. On the left $e$
crosses $\delta(B_j)$ for exactly
$\max\{0,\ \ell(x) - \max\{2,\ell(y)\}\}$ values of $j \ge 3$. We check four
cases. If $\ell(y) \ge 2$: no exclusive crossings, and the layer count
$\ell(x)-\ell(y) \le |S_x \triangle S_y|$. If $\ell(y)=1 \le \ell(x)-1$:
writing $S_y = \{k\}$, the edge crosses $\delta(V_k)$ only, plus
$\ell(x)-2$ layers, totalling $\ell(x)-1$; this equals
$|S_x\triangle S_y|$ if $k \in S_x$ and is smaller by $2$ otherwise.
If $\ell(x)=\ell(y)=1$: no layers; the edge crosses either zero exclusive
boundaries (same index) or two (different indices), matching
$|S_x \triangle S_y| \in \{0,2\}$. If $\ell(y)=0$: the total is $1$ when
$\ell(x)=1$ and $\ell(x)-2$ when $\ell(x)\ge2$, both at most
$\ell(x) = |S_x \triangle S_y|$. 
Thus, the total contribution in each case is bounded by $|S_x \triangle S_y|$, establishing the first inequality. The second inequality follows directly from the definition of $A_i$, which guarantees $|\delta(A_i)| \le \lambda_i + f$.

Next, we provide a  lower bound on the boundary of set $B_j$, for $j \ge 3$:
\begin{equation}
\label{eq:lower}
|\delta(B_j)| \ \ge \ \frac{L}{j-1}.
\end{equation}
For each $i \in [1,L]$, let $P_i$ be the guaranteed path strictly inside $A_i$ from $v$ (level $L$) to $t_i$ (level $1$). Each of these $L$ distinct paths must exit $B_j$ through some edge $(x,y) \in \delta(B_j)$ where $\ell(x) \ge j > \ell(y)$. Because path $P_i$ lies entirely in $A_i$, traversing $(x,y)$ implies $i \in S_y$. Since $\ell(y) \le j-1$, the set $S_y$ contains at most $j-1$ indices. Thus, any single edge in $\delta(B_j)$ can be traversed by at most $j-1$ of our $L$ paths. Since all $L$ paths must cross $\delta(B_j)$, there must be at least $\frac{L}{j-1}$ distinct edges in $\delta(B_j)$.

Substituting this lower bound into our residual upper bound yields:
$$
Lf \;\ge\; \sum_{j=3}^{L} \frac{L}{j-1}
   \;=\; L\sum_{j=2}^{L-1}\frac1j
   \;>\; L\,\ln\!\frac{L-1}{2},
$$
Dividing by $L$ and exponentiating gives $L < 2e^f+1$.
\end{proof}

We now provide a proof of \Cref{lem:overlap}.

\begin{proof}[Proof of \Cref{lem:overlap}]
Let $\I_v = \{i : v \in \A_i\}$ be the set of indices of the cut envelopes containing $v$. By the definition of $\A_i$, if $v \in \A_i$, there must exist at least one specific minimal isolating cut $C_i$ for $t_i$ such that $v \in C_i$ and $|\delta_G(C_i)| \le \lambda_i + f$. 

For each $i \in \I_v$, we select one such ``witness'' cut $C_i$. For each remaining terminal $j \notin \I_v$, we simply select its source-minimal isolating min-cut $C_j$ (which naturally satisfies all required conditions). This gives us a specific collection of cuts $\{C_1, \dots, C_k\}$, exactly one for each terminal, where each cut is a valid minimal isolating cut of capacity at most $\lambda_i+f$.

By \Cref{lem:intersection}, any vertex can belong to at most $\lceil2e^f\rceil$ cuts in such a collection. Since $v$ belongs to $C_i$ for every $i \in \I_v$, we immediately conclude that $|\I_v| \le \lceil2e^f\rceil$.
\end{proof}

\subsection{A Compact FT-oracle for bounded isolating min-cut}
Suppose we wish to report the isolating min-cut values up to a bound of $c > 0$, i.e., for every terminal $t \in T$, report the value $\min (c, \mu_{G - F}(t))$ after a set of $F$ edge failures. For this problem, we show that we can obtain even more compact oracle by combining the $f$-FT-$(s,t)$-min-cut oracle of Ahi et al. \cite{AhiCPPS26} (\Cref{theorem:Ahi_etal-st-oracle}) with \Cref{lem:intersection}, resulting in an $f$-FT $c$-bounded isolating min-cut oracle occupying $2^{poly(f, c)} \cdot \TildeO(n)$ space and $2^{poly(f, c)} \cdot \TildeO(1)$ query time. As can be seen easily, this is near-optimal for small values of $f, c$.

Since we are interested in $c$-bounded isolating cuts, we will henceforth assume that $\mu_G(t) \leq c$ for all $t \in T$. This assumption is justified since we can introduce a new vertex $t'$ in $G$ and connect it to $t$ with $c$ parallel edges, now include $t'$ instead of $t$ in the terminal set. Hence, under this assumption, the problem reduces again to computing an isolating min-cut oracle. We now describe the construction of our desired oracle, which is quite simple:

\medskip

\begin{algorithm}[H]
\caption{Preprocessing for bounded isolating min-cut}
\label{alg:bounded-isolating-preprocessing}
\For{each terminal $t_i \in T$}
{
  Compute the set $\A_i$ using \Cref{lemma:envelopes}.\\
  Build $H_i$ by merging $V\setminus\A_i$ into the super-node $\bar t_i$.\\
  Construct the $f$-FT $(t_i,\bar t_i)$-flow oracle of Ahi et al.~\cite{AhiCPPS26} (\Cref{theorem:Ahi_etal-st-oracle}) on
  $H_i$.
}

\For{each vertex $v \in V$}
{
    Set $J_v \gets $ The set of terminals $t_i \in T$ such that $v \in \A_i$.
}
\end{algorithm}

\medskip

For brevity, we skip the discussion about the preprocessing step and directly analyze the space occupied by the above oracle:  
Since $\mu_G(t_i) \leq c$ for each $t_i \in T$, the oracle of \Cref{theorem:Ahi_etal-st-oracle} on graph $H_i$ takes $2^{O(poly(f, c))} \cdot \TildeO(|\A_i|)$ space. Summing over all terminals $t_i \in T$ and using \Cref{cor:space}, this occupies $2^{O(poly(f, c))} \cdot \sum_i \TildeO(|\A_i|) = 2^{O(poly(f, c))} \cdot \TildeO(n)$ space. Furthermore, it can be seen that $\sum_{v} |J_v| = \sum_i |\A_i|$ and hence, the sets $J_v$ over all vertices $v \in V$ occupy $2^{O(f)} \cdot O(n)$ space. Hence, the total space occupied by the construction is the following:

$$2^{O(poly(f, c))} \cdot \TildeO(n)$$

\paragraph{Query Phase}
Note that we do not use the localization oracle in \Cref{alg:bounded-isolating-preprocessing}, which was previously essential for efficiently identifying the terminals whose isolating min-cut can potentially change. However, our main insight is that efficient enumeration of such terminals is still possible in the regime of small $f$ values, enabled by the bounds of \Cref{lem:intersection}. 

First, we utilize the arguments similar to \Cref{lemma:localization,lem:containment} to make the following observation:

\begin{observation}
    \label{obv:bounded-isolating-localization}
    If the value of bounded $t_i$-isolating min-cut reduces for some $t_i \in T$ after failure of the set $F$ of edges, then there exists a $t_i$-isolating min-cut $(X_i, \bar X_i)$ in the graph $G-F$ and an edge $(u, v) \in F$ such that $u \in X_i$ and $v \in \bar X_i$. Furthermore, $t_i \in J_u$.
\end{observation}

\Cref{obv:bounded-isolating-localization} implies that if a terminal $t \in T$ does not belong to $J_v$ for any $v \in V(F)$, then $\mu_G(t) = \mu_{G-F}(t)$. This motivates an alternate method of identifying potentially affected terminals, and results in the following query algorithm:

\medskip

\begin{algorithm}[H]
\caption{Query-Bounded-IsolatingCut($F$)}
\label{alg:query-bounded-isolating}
Initialize $\displaystyle T_{\text{aff}} \gets \bigcup_{v \in V(F)} J_v$ and the output set $\Gamma \gets \emptyset$.\\

\For{each $t \in T_{\text{aff}}$}
{
  Compute $\mu_{H'_i}(t)$ (where $H'_i = H_i - F \cap E(H_i)$) by querying the $(t_i, \bar t_i)$ oracle of \Cref{theorem:Ahi_etal-st-oracle} on $H_i$ with the failures $F \cap E(H_i)$. \\
  Add $\bigl(t,\mu_{H'_i}(t)\bigr)$ to $\Gamma$ if $\mu_{H'_i}(t)\neq \mu_{G}(t)$.
}

\Return $\Gamma$

\end{algorithm}

\medskip

\paragraph{Query Complexity.} Note that for each $v \in V$, the size of $J_v$ is bounded by $2^{O(f)}$ (\Cref{lem:intersection}). Since $|V(F)| \leq 2f$ and $T_{\text{aff}} = \bigcup_{v \in V(F)} J_v$, we get that $|T_{\text{aff}}| \leq 2^{O(f)}$. Since each query to the oracle of \Cref{theorem:Ahi_etal-st-oracle} takes $2^{O(poly(f, c))} \cdot \TildeO(1)$ time and the \Cref{alg:query-bounded-isolating} makes $|T_{\text{aff}}|$ such queries, the \Cref{alg:query-bounded-isolating} takes the following total time:

$$|T_{\text{aff}}| \cdot 2^{O(poly(f, c))} \cdot \TildeO(1) \leq 2^{O(f)} \cdot 2^{O(poly(f, c))} \cdot \TildeO(1) = 2^{O(poly(f, c))} \cdot \TildeO(1)$$

Thus, we obtain the following result:

\begin{theorem}[$f$-FT Bounded Isolating Min-Cut Oracle]
\label{thm:deletions-bounded-isolating}
Given an $n$-vertex undirected unit-capacity graph $G$ with $m$ edges, a parameter $c > 0$ and
terminal set $T$, there exists an $f$-FT isolating bounded min-cut sensitivity oracle which occupies
$2^{O(poly(f, c))} \cdot \TildeO(n)$
space such that for any
failure set $F$ of at most $f$ edges, it reports the updated $c$-bounded isolated
min-cut capacities of all terminals in $G\setminus F$ in total
$2^{O(poly(f, c))} \cdot \TildeO(1)$
query time with high probability.
\end{theorem}

\section{Application to Steiner Min-Cuts}

As noted by~\cite{LiP20}, the problem of computing $S$-Steiner min-cut can be reduced to isolating min-cuts by sampling vertices from $S$ at multiple rates. Similarly, an $S$-Steiner min-cut sensitivity oracle can be constructed using $O(f \log^2 n)$ isolating min-cut sensitivity oracles (where terminals are subsets of $S$ sampled at specific rates). For sake of completeness, we now discuss how this is achieved. Let $s \in S$ be a fixed representative vertex of $S$, and $S'$ denote the set $S \setminus \{s\}$. For each $i \in \big[1, \lfloor \log_2|S| \rfloor \big]$, let ${\cal R}_i = \{R_i^j \ | \ j \in [16f \log_2 n]\}$ be a family consisting of $16f \log_2 n$ subsets of $S'$, where each $R_i^j$ is constructed by sampling every vertex in $S'$ independently with probability $\frac{1}{2^i}$. 

Let ${\cal R} = \bigcup\limits_{i} {\cal R}_i$. Hence, $\cal R$ consists of $O(f \log^2 n)$ subsets of $S'$. We now claim the following:

\begin{claim}
    \label[claim]{claim:isolating-to-Steiner-helper}
    Suppose $(X_U, Y_U)$ is an $S$-Steiner min-cut in the graph $G+U$, such that $s \in X_U$ and $|U| \leq f$. With high probability, there exists a set $R \in {\cal R}$ such that $|R \cap Y_U| = 1$.  
\end{claim}
\begin{proof}

    Let $k$ be the unique integer such that $|Y_U \cap S| \in [2^k, 2^{k+1})$. 
    Now, fix an edge set $U$ and consider a set $R_k^j \in {\cal R}_k$. 
    
    Since $s \in X_U$, the set $Y_U \cap S = Y_U \cap S'$. Let $Y$ denote the set $Y_U \cap S'$. We know that $|Y| \in [2^k, 2^{k+1}]$.
    
    As every vertex in $R_k^j$ has been sampled with probability $\frac{1}{2^k}$ from $S'$, we get that:
    
    $$\displaystyle
    Pr \big[|R_k^j \cap Y| = 1 \big] = \frac{1}{2^k}|Y| \times \left(1 - \frac{1}{2^k} \right)^{|Y| - 1} \geq \left(1 - \frac{1}{2^k} \right)^{2^{k+1}-1} \geq \frac{1}{8}$$

    Hence, $Pr \big[|R_k^j \cap Y| \neq 1 \big] \leq \frac{7}{8}$. Since all sets in ${\cal R}_k$ are sampled independently, probability that there exists no $j \in [16f \log_2 n]$ such $|R_k^j \cap Y| = 1$ is at most $\left(\frac{7}{8}\right)^{16f \log_2 n} \leq n^{-16f \log_2 \frac{8}{7}} \leq n^{-3f}$.

    Since $U \in (V \times V)^f$, there are $n^{2f}$ possible choices of $U$. Hence, by union bound over all $U$, we get that the desired claim holds over all possible $U$ with probability at least $1 - n^{-f}$, which is at least $1 - n^{-1}$. This shows that for all $U$, there exists a set $R \in {\cal R}$ such that $|R \cap Y_U| = 1$ with high probability.  
\end{proof}

\begin{corollary}
    \label[corollary]{corollary:isolating-to-Steiner-helper}
    With high probability, the following equality holds for all $U \in (V \times V)^f$:
    $\mu_{G+U}(S) = \min_{R \in {\cal R}} \mu_{G+U}^{iso} (R \cup \{s\})$

\end{corollary}

\Cref{corollary:isolating-to-Steiner-helper} suggests a simple strategy to construct $S$-Steiner min-cut $f$-sensitivity oracles from isolating min-cut oracles: Construct the family $\cal R$ from the set $S$, and for each $R \in {\cal R}$, construct the $R \cup \{s\}$-isolating $f$-sensitivity oracle. Then, the query output $S$-Steiner min-cut in $G+U$ will be just the minimum isolating min-cut value obtained over all $O(f \log^2 n)$ isolating min-cut sensitivity oracles. 

\textbf{Remark}: The isolating min-cut oracles of \Cref{theorem:isolating-FT,thm:main-isolating,thm:deletions-bounded-isolating} output a set of terminals $T_{\Delta} \subseteq T$ such that for each $t \in T_{\Delta}$, the $t$-isolating min-cut value changes after a set $U$ of edge updates. We remark that these oracles can be modified to output the value $\mu_{G+U}^{iso}(T)$ in the same space, query bounds. For this, along with the isolating min-cut sensitivity oracle, we also store the $\mu_G(t)$ values for all $t \in T$ in a sorted manner, and then in query phase, compute the following two values:
\begin{itemize}
    \item \textbf{Minimum isolating cut over affected terminals} - $\displaystyle \mu^{aff} = \min_{t \in T_{\Delta}} \mu_{G+U}(t)$. Computed in query phase by just one pass over the set $T_{\Delta}$.
    
    \item \textbf{Minimum isolating cut over unaffected terminals} - $\displaystyle \mu^{unaff} = \min_{t \in T \setminus T_{\Delta}} \mu_{G}(t)$. Computed in query phase in $O(|T_{\Delta}|)$ time as $\mu_{G}(t)$ are stored in sorted manner and hence, just need to output the smallest index $i$ such that $t_i \notin T_{\Delta}$.
\end{itemize} 

Then, one can observe that $\mu_{G+U}^{iso}(T) = min(\mu^{aff}, \mu_{unaff})$.  

Using the above remark, we now analyze the space complexity and query time for such $S$-Steiner min-cut oracles.

\subsection{Steiner Min-Cut Oracles for Exact Min-cuts}

Using \Cref{claim:isolating-to-Steiner-helper} and \Cref{theorem:isolating-FT}, we get the following results for $S$-Steiner min-cut sensitivity oracle:

\begin{theorem}
    \label{theorem:Steiner-sensitivity-oracles-insertionDeletion-unbounded}

    Let $G$ be an undirected graph on $n$ vertices with Steiner set $S$, and let
    $f$ be a parameter. There is an $f$-sensitivity Steiner min-cut oracle
    occupying 
    $\TildeO(f^3 |S| n^2)$
    space, built in
    $\TildeO(f|S| (fn)^{\omega})$ time, which for any update set $U$
    with $|U|\le f$ reports in $\TildeO(f^{3\omega+2})$ time the value of $S$-Steiner min-cut in the graph $G+U$ with high probability.


\end{theorem}
\begin{proof}
    Using the bounds from \Cref{theorem:isolating-FT}, the preprocessing time is equal to $\sum_{R \in {\cal R}} \TildeO(|R| (fn)^{\omega}) = \TildeO(f|S| (fn)^{\omega})$.
    Similarly, space required is the following:
    $$\sum_{R \in {\cal R}} \TildeO\bigl(f^2 n + f^2 |R| (n - |R|)^2\bigr) = \sum_{R \in {\cal R}} \TildeO(|R| (fn)^2) = \TildeO(f^3 |S| n^2)$$
    The query time is $f \times \TildeO(f^{3\omega+1}) = \TildeO(f^{3\omega+2})$.
\end{proof}



Similarly, combining \Cref{claim:isolating-to-Steiner-helper} with \Cref{thm:main-isolating} gives the following result (we skip the preprocessing bounds for conciseness):

\begin{theorem}
    \label{theorem:Steiner-sensitivity-oracles-deletion-unbounded}


    For an $n$-vertex undirected unit-capacity graph $G$ with $m$ edges and Steiner set $S$, an $f$-FT Steiner min-cut sensitivity oracle occupying $\TildeO\bigl(2^{O(f)}n^2\bigr)$ space can be constructed, such that for any failure set $F$ of at most $f$ edges, it reports the updated Steiner min-cut value of $G \setminus F$ in total $\TildeO(f^{3\omega+2})$
    query time with high probability.
\end{theorem}
\begin{proof}
    Using the bounds from \Cref{thm:main-isolating}, the space required is $\sum_{R \in {\cal R}} \TildeO\bigl(f^2n+2^{O(f)}(n-|R|)^2\bigr) = \TildeO\bigl(2^{O(f)}n^2\bigr)$ and query time is $f \times \TildeO(f^{3\omega+1}) = \TildeO(f^{3\omega+2})$.
    
    


\end{proof}

\subsection{Steiner Min-Cut Oracles for Bounded Min-cuts}

Given a parameter $c > 0$ and a Steiner set $S \subseteq V$, suppose we are interested in reporting the bounded Steiner min-cut value, i.e., $min(c, \mu(S))$. Here, we give two sensitivity oracles for different parameter regimes.

\paragraph{Deletions only, near-optimal bounds for small $c, f$} The oracle construction is straightforward in this domain, and can be obtained by directly combining \Cref{claim:isolating-to-Steiner-helper} and \Cref{thm:deletions-bounded-isolating}. Doing so, we obtain the following result\footnote{We skip the proof as its a direct application}:

\begin{theorem}
    \label{theorem:Steiner-sensitivity-oracles-deletion-bounded}

    Given an $n$-vertex undirected unit-capacity graph $G$ with $m$ edges, a parameter $c > 0$ and a Steiner set $S \subseteq V$, there exists an $f$-FT Steiner min-cut sensitivity oracle which occupies $2^{O(poly(f, c))} \cdot \TildeO(n)$ space such that for any failure set $F$ of at most $f$ edges, it reports the updated $c$-bounded Steiner min-cut value in the graph $G\setminus F$ in total $2^{O(poly(f, c))} \cdot \TildeO(1)$ query time with high probability.
\end{theorem}

\paragraph{Insertions + Deletions allowed} 

Here, we show that one can utilize the all-pair bounded min-cut oracle of \Cref{theorem:FT-all-pairs-flow} and combine it with the ideas of \Cref{theorem:isolating-FT} to obtain a $c$-bounded Steiner min-cut sensitivity oracle, handling both insertions and deletions with better bounds than the oracle of \Cref{theorem:Steiner-sensitivity-oracles-insertionDeletion-unbounded} for small values of $c$.

The main idea is the following: Suppose we have successfully sampled the set of terminals $T^\ast \subseteq S$ such that the $S$-Steiner min-cut in $G + U$ is equivalent to the isolating min-cut of $T^\ast$. Recall that in query phase of \Cref{theorem:isolating-FT} (i.e., \Cref{alg:report}), we first use the localization oracle (\Cref{thm:localization-oracle}) to find the set $J$ of at most $2f$ terminals whose isolating cut can change. Then, for each terminal $t \in J$, we use the $f$-sensitivity $(t, T^\ast \setminus \{t\})$-min-cut oracle to find the updated isolating min-cut for $t$.

However, we observe that instead of querying $(t, T^\ast \setminus \{t\})$-min-cut value in the updated graph, we can instead query the $(t, t')$-min-cut value (where $t'$ is any arbitrary vertex in $T^\ast \setminus \{t\}$) for computing the updated Steiner min-cut value. This is because isolating min-cut value of $T^\ast$ is equal to $S$-Steiner min-cut value in $G+U$ and hence, $\mu_{G+U}^{iso}(T^\ast) = \mu_{G+U}(t^\ast, T^\ast \setminus \{t^\ast\}) = \mu_{G+U}(t^\ast, t')$, for some $t^\ast \in T$ and any $t' \in T^\ast \setminus \{t^\ast\}$. Hence, instead of storing the $(t, T^\ast \setminus \{t\})$-min-cut sensitivity oracles for all $t \in T^\ast$, we just store one all-pair bounded min-cut sensitivity oracle (\Cref{theorem:FT-all-pairs-flow}).

\medskip

\textbf{Space Complexity.} Since we only need to store the localization oracle (\Cref{thm:localization-oracle}) and the all-pair bounded min-cut sensitivity oracle (\Cref{theorem:FT-all-pairs-flow}) for each sample $T \subseteq S$ and there are $O(f \log^2 n)$ such samples, the total space required is $poly(c, f) \cdot \TildeO(n^2)$.

\medskip

\textbf{Query Complexity.} We first discuss the query phase for each sample $T \subseteq S$. In the query phase, the localization oracle takes $poly(f) \cdot \TildeO(1)$ query time for identifying the set $T_{\text{aff}}$ consisting of at most $2f$ vertices, which we need to test. Then, the all-pair bounded min-cut oracle takes $poly(c, f) \cdot \TildeO(1)$ time to compute $\mu_{G+U}(t, t')$ for each $t \in T_{\text{aff}}$ and some $t' \in T \setminus \{t\}$. Hence, for each sample $T \subseteq S$, the oracle takes $poly(c, f) \cdot \TildeO(1)$ time.
Since  there are $O(f \log^2 n)$ such samples, the total query time is $poly(c, f) \cdot  \TildeO(1)$.

\medskip

Hence, we obtain the following theorem:

\begin{theorem}
    \label{theorem:Steiner-sensitivity-oracles-insertionDeletion-bounded}
    
    Let $G$ be an undirected graph on $n$ vertices with Steiner set $S$, and let $f$ be a parameter. There exists an $f$-sensitivity Steiner min-cut oracle occupying  $poly(f, c) \cdot \TildeO (n^2)$ space, built in $poly(f, c) \cdot \TildeO(n^{\omega})$ time, which for any update set $U$
    with $|U|\le f$ reports in $poly(f, c) \cdot \TildeO(1)$ time the value of $S$-Steiner min-cut in the updated graph $G+U$ with high probability.
\end{theorem}

\section{Lower Bounds}

We extend the space lower bound construction of dual-failure Steiner min-cut oracles of \cite{Bhanja25} to obtain the following bounds:   

\begin{theorem}
\label{theorem:2ft-Steiner-lb}
There exists an $n$-vertex undirected unit-capacity multi-graph $G=(V,E)$ and a vertex set $S\subseteq V$, such that any $2$-edge fault-tolerant oracle that can report the $S$-Steiner min-cut requires $\Omega(n + (n-|S|)^2)$ bits of space.
\end{theorem}
\begin{proof}
We assume that $|S| \geq 3$ (For $|S| = 2$, the statement holds due to the $\Omega((n-|S|)^2)$ lower bound of \cite{Bhanja25}). Let $k = |S|$ and $p = \lfloor (n-k)/2 \rfloor$. 
We show that the dual-failure $S$-Steiner min-cut queries require $\Omega(k + p^2)$ bits of space (note that this can alternately be written as $\Omega(n + (n-|S|)^2)$). 

Let $M \in \{0,1\}^{p \times p}$ be an arbitrary $0-1$ matrix and $b$ be an additional sequence of $k-2$ independent bits.
Now, consider two distinct terminals $s, t \in S$ and partition the set of the $n-k$ non-terminals into $X = \{x_1, \dots, x_p\}$ and $Y = \{y_1, \dots, y_p\}$. We construct a graph $G = (V,E)$ as the union of two subgraphs $G_1$ and $G_2$ that share exactly the terminal $t$, defined as follows:

\begin{itemize}

\item
\emph{The Bipartite Gadget $G_1$:}
This gadget is same as the lower bound gadget of \cite{Bhanja25}. It is defined as follows:
Let the vertex set of $G_1$ is $X \cup Y \cup \{s, t\}$. We add the following fixed edges: 
For every $i,j$ with $M_{i,j} = 1$, we add the edges $\{(s, x_i), (y_j, t), (x_i, y_j)\}$ to $G_1$ (note that this can result in parallel edges of form $(s, x_i)$ or $(y_j, t)$). The $(s,t)$-min-cut value in $G_1$ is $\mu_{G_1}(s, t)$.

\item 
\emph{The Line Gadget $G_2$:} 
The vertex set of $G_2$ is $S \setminus \{s\}$, which we write as $\{t, v_1, v_2, \dots, v_{k-2}\}$. The graph $G_2$ is defined as a line graph of the form $v_0 - v_1 - v_2 - \dots - v_{k-2}$, where $v_0 = t$. Each consecutive pair of vertices has some parallel edges, which are given as follows: For $i \in [k-2]$, the pair $(v_{i-1}, v_i)$ has $\mu_{G_1}(s, t) + b_i$ parallel edges, where $b_i$ is the $i^{th}$ bit of $b$. 

\end{itemize}

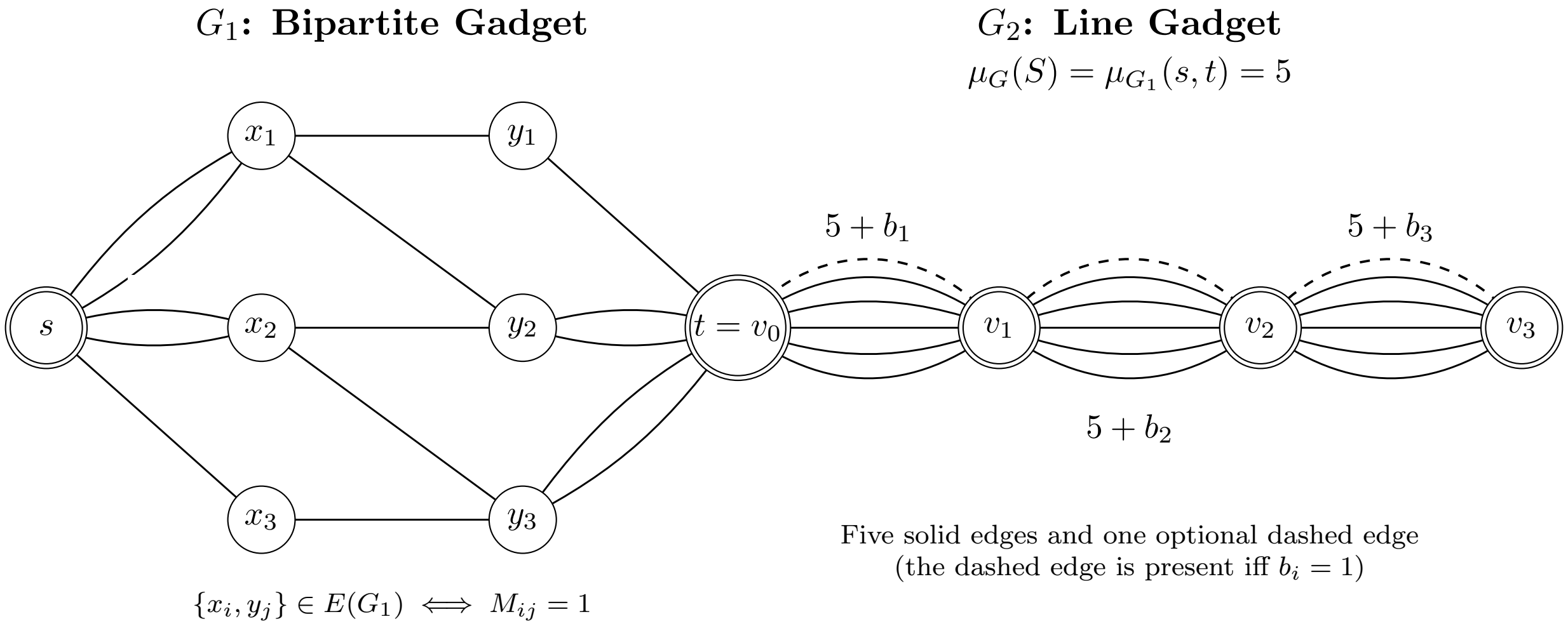
\begin{figure}[!ht]
\centering

    \begin{tikzpicture}[
        terminal/.style={
            circle, draw, double, double distance=1pt,
            minimum size=8mm, inner sep=1pt, fill=white
        },
        vertex/.style={
            circle, draw,
            minimum size=7mm, inner sep=1pt, fill=white
        },
        edge/.style={draw, line width=0.55pt},
        xscale=0.8,
        optional/.style={draw, dashed, line width=0.7pt},
        every node/.style={font=\small}
    ]


    \coordinate (s) at (0,0);
    \coordinate (t) at (9,0);

    \coordinate (x-1) at (2.8,2);
    \coordinate (x-2) at (2.8,0);
    \coordinate (x-3) at (2.8,-2);

    \coordinate (y-1) at (6.2,2);
    \coordinate (y-2) at (6.2,0);
    \coordinate (y-3) at (6.2,-2);


    \coordinate (v-0) at (9,0);
    \coordinate (v-1) at (12.4,0);
    \coordinate (v-2) at (15.8,0);
    \coordinate (v-3) at (19.2,0);


    \newcommand{\drawTwo}[2]{
        \draw[edge] (#1) to[bend left=13] (#2);
        \draw[edge] (#1) to[bend right=13] (#2);
    }

    \newcommand{\drawFiveOptional}[2]{
        \draw[edge] (#1) to[bend left=32] (#2);
        \draw[edge] (#1) to[bend left=16] (#2);
        \draw[edge] (#1) -- (#2);
        \draw[edge] (#1) to[bend right=16] (#2);
        \draw[edge] (#1) to[bend right=32] (#2);

        \draw[optional] (#1) to[bend left=46] (#2);
    }



    \draw[edge] (x-1) -- (y-1);
    \draw[edge] (x-1) -- (y-2);
    \draw[edge] (x-2) -- (y-2);
    \draw[edge] (x-2) -- (y-3);
    \draw[edge] (x-3) -- (y-3);


    \drawTwo{s}{x-1};
    \drawTwo{s}{x-2};
    \draw[edge] (s) -- (x-3);

    \node[fill=white, inner sep=2pt] at (1.0,1.45) {};
    \node[fill=white, inner sep=2pt] at (1.15,0.48) {};
    \node[fill=white, inner sep=2pt] at (1.0,-1.35) {};


    \draw[edge] (y-1) -- (t);
    \drawTwo{y-2}{t};
    \drawTwo{y-3}{t};

    \node[fill=white, inner sep=2pt] at (7.85,1.45) {};
    \node[fill=white, inner sep=2pt] at (7.85,0.48) {};
    \node[fill=white, inner sep=2pt] at (7.85,-1.35) {};


    \drawFiveOptional{v-0}{v-1};
    \drawFiveOptional{v-1}{v-2};
    \drawFiveOptional{v-2}{v-3};

    \node[fill=white, inner sep=2pt]
        at (10.7,1.05) {$5+b_1$};

    \node[fill=white, inner sep=2pt]
        at (14.1,-1.05) {$5+b_2$};

    \node[fill=white, inner sep=2pt]
        at (17.5,1.05) {$5+b_3$};


    \node[terminal] at (s) {$s$};
    \node[terminal] at (t) {$t=v_0$};

    \foreach \i in {1,2,3} {
        \node[vertex] at (x-\i) {$x_{\i}$};
        \node[vertex] at (y-\i) {$y_{\i}$};
    }

    \node[terminal] at (v-1) {$v_1$};
    \node[terminal] at (v-2) {$v_2$};
    \node[terminal] at (v-3) {$v_3$};


    \node[font=\bfseries] at (4.5,3.15)
        {$G_1$: Bipartite Gadget};

    \node[font=\bfseries] at (14.1,3.15)
        {$G_2$: Line Gadget};

    \node[font=\small] at (14.1,2.65)
        {$\mu_G(S)=\mu_{G_1}(s,t)=5$};


    \node[font=\scriptsize] at (4.5,-2.9)
        {$\{x_i,y_j\}\in E(G_1)
        \iff M_{ij}=1$};

    \node[font=\scriptsize,align=center] at (14.1,-2.35)
        {Five solid edges and one optional dashed edge\\
        (the dashed edge is present iff $b_i=1$)};

    \end{tikzpicture}
\caption{Depiction of the graph $G$ of \Cref{theorem:2ft-Steiner-lb} consisting of gadgets $G_1, G_2$. The double circled vertices are the Steiner vertices. Note that $p = 3$ and $k = 5$.}
\label{fig:lower-bound-graph}
\end{figure}

The above graph
 is depicted in \Cref{fig:lower-bound-graph}.
It can be seen that the value of Steiner min-cut $\mu_G(S)$ is equal to $\mu_{G_1}(s,t)$. Now we claim that the entries of matrix $M$ and sequence $b$ can be computed using dual failure $S$-Steiner min-cut queries on the graph $G$. 

\begin{itemize}
    \item {\bf Computing $M_{i, j}$}: We show that on the failure of edges $F_1 = \{(s, x_i), (y_j, t)\}$, the Steiner min-cut reduces by exactly one if the edge $(x_i, y_j)$ exists in $G$, else it reduces by two. 
    
    We first observe that $\mu_{G-F_1}(S) = \mu_{G-F_1}(s,t)$. This is because there are at least $\mu_{G_1}(s,t)$ parallel edges between each consecutive pair of the line gadget $G_2$ and hence, the Steiner cuts of $G - F_1$ with both $s, t$ on the same side will have capacity of at least $\mu_{G_1}(s,t)$, which is equal to $\mu_{G}(s,t)$. Hence, $s,t$ will be separated in at least one Steiner min-cut of $G - F_1$.

    Now, similar to the lower bound proof in \cite{Bhanja25}, we note that on deletion of $F_1$, the $(s,t)$-min-cut reduces by exactly one if $(x_i, y_j)$ exists in $G$, else it reduces by two. This is because if $(x_i,y_j) \in E$, then upon the failure of edges in $F_1$, the flow entering node $x_i$ can be rerouted through edge $(x_i,y_j)$ to exit from node $y_j$, reducing the $(s,t)$-max-flow in $G$ by exactly one. Such rerouting is not feasible if edge $(x_i,y_j)$ is not in $G$.

    \item {\bf Computing $b_{i}$}: Here, it is easy to observe that on the failure of a single edge of the form $e = (v_{i-1}, v_i)$, the Steiner min-cut of $G$ reduces by exactly one if the vertex pair $v_{i-1}, v_i$ initially had exactly $\mu_{G_1}(s,t)$ parallel edges, thereby implying that $b_i = 0$. Similarly, if $b_i = 1$, then the Steiner min-cut value remains the same on deletion of $e$. 
\end{itemize} 

Hence, the matrix $M$ and the sequence $b$ can be computed using the dual fault-tolerant $S$-Steiner min-cut oracle. Since each entry of $M, p$ are independent $0-1$ values, hence at least $\Omega(p^2 + k-2)$ bits of information is needed to store them, which gives the required $\Omega(k + p^2)$ space lower bound on the dual fault-tolerant $S$-Steiner min-cut oracle. This proves the desired claim.
\end{proof}

We further note that the construction of \Cref{theorem:2ft-Steiner-lb} also gives a lower bound for dual fault-tolerant isolating min-cut oracle (we note this without proof, as it is similar to the proof of \Cref{theorem:2ft-Steiner-lb}).  

\begin{theorem}
\label{theorem:2ft-isolated-lb}
There exists an $n$-vertex undirected unit-capacity multi-graph $G=(V,E)$ and a terminal set $T\subseteq V$, such that any $2$-edge fault-tolerant oracle that can report the isolating min-cut for all terminals in $T$ requires $\Omega(n + (n-|T|)^2)$ bits of space.
\end{theorem}

\section{Conclusion and Open Problems}
In this work, we studied the isolating min-cut sensitivity oracles, which resulted in the first construction of polynomial space Steiner min-cut sensitivity oracles with efficient query times, for arbitrary number of updates.

The first natural open problem is to reduce the space of our sensitivity oracles, while maintaining efficient query times (and possibly reducing its dependence on the parameter $f$). While the lower bound of \Cref{theorem:2ft-isolated-lb} implies that the deletion-only oracle of \Cref{thm:main-isolating} is essentially tight, it remains an open problem to close the gap for deletion-only Steiner min-cut sensitivity oracles. Furthermore, reducing the space complexity for oracles handling edge insertions remains a challenging open problem. 

An initial approach to attack this might be to handle just the $(s,t)$-min-cut setting first. Note that Ahi et al.~\cite{AhiCPPS26} presented an $(s,t)$-min-cut sensitivity oracle with linear space and near-linear query time, for constant $\lambda, f$. For larger values of $\lambda$, the $(s,t)$-min-cut sensitivity oracle of \cite{ChoudharyKS26} is optimal, requiring $\TildeO_f(n^2)$ space and $\TildeO_f(1)$ query time. The $S$-Steiner min-cut oracle of \Cref{theorem:Steiner-sensitivity-oracles-insertionDeletion-unbounded} can handle large values of $\lambda$ and \Cref{theorem:Steiner-sensitivity-oracles-insertionDeletion-bounded} can handle smaller values of $\lambda$. 
However, it is an interesting open problem to design a near-linear size and near-constant query time oracle for constant $\lambda, f$, even in the case when edge insertions are allowed. Since similar construction exists for global min-cuts~\cite{JinS22, JinST24}, it might be possible to get some interesting results for Steiner cuts as well. We believe some new structural insights will be needed for the same. 

\cite{Bhanja25} also raised an open problem of generalizing the {\em connectivity carcass} of Dinitz and Vainshtein~\cite{DinitzV94, DinitzV00} to Steiner cuts of higher values. We note that the {\em connectivity carcass} critically used a property of cuts known as the {\em 3-star lemma}, and \Cref{lem:intersection} can be thought of as a generalization of the {\em 3-star lemma}. Hence it may be helpful for generalising the {\em connectivity carcass} to Steiner cuts of higher values. Furthermore, study of a carcass-like structure for isolating cuts may be a useful primitive in itself, potentially leading to novel structural breakthroughs.  
\Cref{lem:intersection} may be of independent interest to the parameterized community as well. 

Furthermore, the problem of constructing an oracle of Steiner min-cuts in directed graphs is still open. This seems harder than undirected setting, as we don't have any directed equivalent of isolating min-cuts technique. While we know $(s,t)$-min-cut and global min-cut sensitivity oracles in the directed setting~\cite{ChoudharyKS26}, the progress for Steiner min-cuts, even for $f \leq 2$ case has only been for undirected graphs~\cite{Bhanja24, Bhanja25}. 

\section{Acknowledgments}

\textbf{AI Disclosure:} 
The authors formulated the hypothesis of \Cref{lem:intersection}, and used ChatGPT 5.6 Plus to generate a proof, which was then verified and rewritten. 
AI was also used to generate TikZ code for the figures. 
All remaining contributions in this work are entirely by the authors.

\bibliographystyle{alpha}
\bibliography{ref}

\end{document}